\pdfoutput=1

\documentclass[11pt]{article}

\usepackage{placeins}
\usepackage[numbers,sort&compress]{natbib}

\usepackage{amsthm}
\usepackage{array}
\usepackage[figure,algo2e,linesnumbered,vlined]{algorithm2e}
\usepackage{algorithmicx}
\usepackage{algorithm}
\usepackage[noend]{algpseudocode}
\usepackage{graphicx}
\usepackage{varwidth}
\usepackage{xspace}
\usepackage{url}
\usepackage{booktabs}
\usepackage{subcaption}
\usepackage{authblk}
\usepackage{multicol}
\usepackage{appendix}
\usepackage{placeins}
\usepackage{moresize}
\usepackage{pifont}

\newcommand{\cmark}{\textcolor{green}{\ding{52}}}%
\newcommand{\xmark}{\textcolor{red}{\ding{56}}}%

\usepackage[T1]{fontenc}
\usepackage[tt=false]{libertine}
\usepackage[libertine]{newtxmath}
\usepackage{inconsolata}
\usepackage{geometry}
\SetInd{0.2em}{0.4em}

\SetCommentSty{mycommfont}

\SetAlFnt{\scriptsize\sf}

\usepackage{mathtools}
\usepackage{listings}
\usepackage{xcolor}
\usepackage{lstlinebgrd}

\newtheorem{theorem}{Theorem}

\usepackage{booktabs}

\author{Xi Wang, Ruslan Nikolaev}
\affil{xkw5215@psu.edu, rnikola@psu.edu\\Pennsylvania State University, USA}

\date{}
\begin{document}
\title{FPSQ: Flexible and Performant Segmented Queues with Lock-Free and Wait-Free Progress and Two-Level Index Access}

\maketitle

\begin{abstract}
Concurrent programming is central to modern language ecosystems, including Java, C++, Rust, and Go. Multi-producer multi-consumer (MPMC) queues are fundamental building blocks for message passing, concurrent collections, and coordination libraries, underpinning channel-based communication mechanisms such as Go channels. Their performance, progress guarantees, and memory bounds affect the scalability and predictability of systems built on top of them, while portability determines where they can be implemented and deployed. Wait-free queues have also proved useful for implementing security-sensitive, Go-like channels. However, existing queue designs make competing tradeoffs among performance, memory consumption, progress guarantees, flexibility, and portability. In particular, some designs rely on non-standard atomic primitives, limiting their portability across programming languages and platforms. Furthermore, state-of-the-art queues, LCRQ and LPRQ, offer high performance but provide lock-free rather than wait-free progress; their lock-free configurations also support only unbounded queues and may incur higher memory consumption. Alternative queues, SCQ and wCQ, offer greater flexibility and memory efficiency but incur performance overheads, particularly for wait-free operations, as exemplified by wCQ.

We present FPSQ, a novel MPMC queue design that leverages thread-local caching and three underlying ring buffers. FPSQ combines the flexibility of SCQ and wCQ with performance on par with LCRQ and LPRQ, while providing a portable, non-blocking implementation. Its wait-free variant substantially outperforms wCQ. FPSQ supports elements of arbitrary types and variable sizes, both bounded and unbounded queues, and both lock-free and wait-free progress guarantees. Moreover, it provides strict upper bounds on memory consumption, enabling predictable resource usage. By combining a portable lock-free implementation, a high-performance wait-free variant, and strict memory bounds with flexible queue configurations, FPSQ offers a practical foundation for high-performance concurrent libraries and communication abstractions.

\end{abstract}

\algnewcommand{\Null}{\textbf{null}}%
\algnewcommand{\Last}{\textbf{last}}
\algnewcommand{\algorithmicgoto}{\textbf{goto}}%
\algnewcommand{\Goto}[1]{\algorithmicgoto~\ref{#1}}%
\algdef{SE}[DOWHILE]{Do}{doWhile}{\algorithmicdo}[1]{\algorithmicwhile\ #1}%
\algnewcommand\Not{\textbf{!}}
\algnewcommand\AndOp{\textbf{and}\xspace}
\algnewcommand\ModOp{\textbf{mod}\xspace}
\algnewcommand\OrOp{\textbf{or}\xspace}

\SetKw{Break}{break}
\SetKw{Continue}{continue}
\SetKwIF{If}{ElseIf}{Else}{if (}{)}{else if}{else}{endif}

\SetKwRepeat{Do}{do}{while}
\SetKwProg{Fn}{}{}{}
\newcommand{\removelatexerror}{\let\@latex@error\@gobble}

\algnewcommand{\LineComment}[1]{\State \(\triangleright\) #1}

\SetKwRepeat{Struct}{struct \{}{\}}
\SetKwRepeat{TemplateStruct}{template <T> struct \{}{\}}

\def\keywords{\vspace{.5em}
{\noindent{\textit{Keywords}:\,\relax%
}}}
\def\endkeywords{\par}

\keywords{non-blocking, wait-free, lock-free, FIFO queue, ring buffer}

\section{Introduction}
Concurrent queues are fundamental building blocks of modern
programming languages and multicore systems. Java provides concurrent
collections~\cite{JAVA_CONCURRENT_COLLECTIONS}, Go uses channels~\cite{GO_CHANNELS} as a core
communication abstraction, Rust provides standard-library channels
and synchronization primitives~\cite{RUST_MPSC}, and C++ offers general-purpose
concurrency support alongside concurrent data structures in libraries
such as Boost.Lockfree~\cite{BOOST}. Their underlying implementations must
balance throughput and latency against memory consumption, progress
guarantees, and portability. These tradeoffs are particularly
important for ring-buffer-based queues, which are attractive when
efficient FIFO operations and predictable resource usage are required.

High-performance multi-producer multi-consumer (MPMC) queues, such as LCRQ~\cite{Morrison:2013:FCQ:2442516.2442527}, LPRQ~\cite{LPRQ}, and SCQ~\cite{nikolaev:LIPIcs:2019:11335}, use atomic fetch-and-add (FAA) operations to reserve queue positions and compare-and-swap (CAS) operations to manage ring-buffer entries. Unlike CAS-based retry loops, FAA reserves positions in a single atomic operation, avoiding retries when updating a shared counter.\footnote{FAA atomically updates a counter and returns its previous value .} However, contention on shared counters can still limit scalability as the number of threads increases.

Beyond performance, progress guarantees are particularly important when queues underpin higher-level communication abstractions. A \emph{lock-free} algorithm guarantees system-wide progress, but individual operations may starve. In contrast, a \emph{wait-free} algorithm guarantees that every operation completes within a \emph{bounded} number of its own steps, independently of the progress of other threads. Parsec~\cite{parsec} recently demonstrated how such bounds can help reason about anomalous delays and denial-of-service attacks. Although wait-freedom does not guarantee bounded wall-clock latency under arbitrary scheduling or hardware interference, it provides stronger operation-level progress guarantees than lock-freedom and can help limit algorithmic sources of unbounded delay. However, achieving wait-freedom without sacrificing performance, let alone portability remains challenging.

State-of-the-art FAA-based lock-free queues~\cite{Morrison:2013:FCQ:2442516.2442527,nikolaev:LIPIcs:2019:11335,LPRQ} share a common design principle: they separate the reservation of queue positions from the management of individual ring-buffer entries. To support this separation, they maintain cycle information in both the head and tail indices and the ring-buffer entries. Despite this similarity, they differ in performance, portability, progress guarantees, and other design trade-offs. LCRQ~\cite{Morrison:2013:FCQ:2442516.2442527} and LPRQ~\cite{LPRQ} rely on an outer layer to ensure lock-free progress, which introduces a dependency on the underlying memory allocator. If that allocator does not guarantee lock-free progress, the overall queue implementation may not be lock-free. In contrast, SCQ~\cite{nikolaev:LIPIcs:2019:11335} can provide lock-free progress as a standalone ring buffer, but evaluations reported in prior work~\cite{LPRQ} find that it often performs worse than LCRQ and LPRQ.

Wait-free queues face additional challenges. YMC~\cite{Yang:2016:WQF:2851141.2851168} offers performance comparable to LCRQ and LPRQ; however, a flaw has been identified~\cite{YMCbug}: YMC's memory usage is unbounded, and thus the queue can block when memory is exhausted. wCQ~\cite{wcq}, a wait-free variant of SCQ, addresses this problem but inherits SCQ's performance weakness. We also note that SCQ provides two versions:\footnote{We adopt the names from SCQ's source code as the paper itself~\cite{nikolaev:LIPIcs:2019:11335} does not give explicit names to the variants.} one that uses two ring buffers and indirection (SCQD), and another that is faster but relies on double-width CAS, similar to LCRQ (SCQ2). wCQ offers functionality similar to SCQD while using double-width CAS to implement wait-free synchronization. However, it cannot adopt the faster SCQ2 design, because making this design wait-free would require triple-width CAS, which is unsupported by existing hardware.

Finally, a recent work, Distributed FAA (DFAA)~\cite{DFAA}, improves the scalability of FAA by introducing a mechanism that delegates counter increments to multiple aggregators, thereby reducing contention on a single memory address. While DFAA mostly benefits all state-of-the-art queues, we show that the faster SCQ variant, SCQ2, is an outlier: it heavily relies on atomic LOAD operations on the same variable accessed by FAA, which limits the effectiveness of DFAA.

In this paper, we present a family of flexible and performant segmented queues (FPSQ) that addresses the above challenges. Our key contribution is that, by \textbf{fundamentally optimizing} SCQD, we can build a queue that matches the performance of state-of-the-art lock-free queues while also enabling the construction of the \textbf{fastest wait-free queue} currently available. It further improves support for DFAA-like optimizations. Surprisingly, the benefits of FPSQ go beyond performance and extensibility. The new queue also achieves the tightest memory bound, with a bound that is even lower than those of SCQD and SCQ2. Finally, FPSQ preserves SCQD's excellent hardware portability, e.g., it avoids double-width CAS for its lock-free version.

FPSQ's key insight is that it is built from three rather than two internal ring buffers: \textbf{one main} queue and \textbf{two auxiliary} queues. A thread-local cache eliminates the need for operations on the second queue used in SCQD. Thus, the cost is largely dominated by the main queue alone. Any occasional excess or deficit of thread-local elements is handled via the two auxiliary queues, which together effectively implement an internal smaller slow-path SCQD queue.

Our evaluation shows that both the lock-free and wait-free variants of FPSQ achieve performance close to that of LCRQ and LPRQ, two of the fastest lock-free queues. We also demonstrate that FPSQ ring buffers can be composed to support unbounded queues while achieving substantially better memory efficiency in practice than LCRQ and LPRQ.

\section{Background}
\label{sec:background}

\subsection{Preliminaries}
\subsubsection*{Lock- and wait-free algorithms}
An algorithm is \emph{lock-free} if at least one thread can progress within a finite number of steps. An algorithm is \emph{wait-free} if \emph{all} threads can progress within a finite number of steps. Conversely, in \emph{lock-based} algorithms, if the thread holding the lock is preempted, all other threads must wait for this lock before making progress.

\subsubsection*{Atomic primitives}
Lock- and wait-free algorithms are constructed using atomic primitives. CAS (compare-and-swap) and FAA (fetch-and-add) are two common atomic primitives.
CAS is typically used in a loop and may fail due to contention, leading to many failed loop iterations that need to be repeated. Conversely, \textbf{FAA never fails} and has better scalability than CAS, as reported in previous works~\cite{Morrison:2013:FCQ:2442516.2442527, nikolaev:LIPIcs:2019:11335, LPRQ}.

However, even with FAA, under high thread counts, a single shared variable becomes a hotspot, leading to cache line bouncing and performance degradation. Aggregating funnels~\cite{DFAA}, also known as DFAA (distributed fetch-and-add), divides the variable into multiple aggregators and assigns threads to different aggregators. By distributing operations, DFAA yields better scalability than hardware FAA.

Finally, CAS and FAA operate on single words. Some architectures, such as x86-64~\cite{intel:manual} and ARM64~\cite{arm:manual}, support CAS2 (double-width CAS), while other architectures, such as RISC-V~\cite{riscv:manual} do not support CAS2, which prevents CAS2-based lock-free algorithms (e.g., LCRQ~\cite{Morrison:2013:FCQ:2442516.2442527}) from being deployed in these architectures. Furthermore, some programming languages, e.g., Java, Kotlin, and Go, do not expose CAS2~\cite{LPRQ}, which also limits the implementation of CAS2-based queues.

\subsubsection*{Safe memory reclamation (SMR)}
In concurrent data structures, multiple threads may access and manipulate the same memory location simultaneously. When one thread is about to release this memory, it needs to ensure that all other threads have safely left this memory location; otherwise, a Use-After-Free (UAF) problem may occur.

Programming languages such as C, C++, and Rust do not provide automatic garbage collection; therefore, concurrent data structures require Safe Memory Reclamation (SMR) to avoid the UAF problem. For bounded memory usage and strict progress guaranties, more complex and expensive algorithms such as Hazard Pointers~\cite{hazardPointers} are necessary.
LCRQ~\cite{Morrison:2013:FCQ:2442516.2442527}, LPRQ~\cite{LPRQ}, and YMC~\cite{Yang:2016:WQF:2851141.2851168} inherently require SMR, while SCQ~\cite{nikolaev:LIPIcs:2019:11335} and wCQ~\cite{wcq} can fully avoid it, which makes them more attractive.

\subsubsection*{Infinite array queue}
FAA-based queues require contiguous memory, allowing for the acquisition and return of queue slots via FAA. The simplest prototype of an FAA-based concurrent queue is the \emph{infinite array queue}, which assumes an infinite amount of memory. 

All entries in the infinite array queue are initialized as a reserved value $\bot$. As shown in Figure~\ref{alg:infinite}, an enqueuer performs FAA on \emph{Tail} to reserve a slot for a new element, and attempts to write the element into that slot through SWAP. If failed, i.e., the old value of this slot is not $\bot$, the enqueuer moves to the next slot and retries until it succeeds.

Likewise, dequeuers advance \emph{Head} via FAA and then SWAP the corresponding slot with the reserved value $\top$. If the old value is not $\bot$, a valid element has already been written, so the dequeuer retrieves it. Otherwise, it advances to the next slot and repeats the process.

\subsection{Challenges}
The infinite array queue is not a practical ring buffer and has several drawbacks. Since memory is \emph{finite}, it must either enforce bounded memory usage or dynamically expand using a memory allocator. The latter creates an unbounded queue rather than a true ring buffer and requires SMR.

Second, when the queue is arranged in a circular form, the \emph{Head} may catch up with and exceed the \emph{Tail}, thus violating the FIFO semantics. Dequeuing from the past or the future will break the FIFO semantics, as discussed in \cite{LPRQ}.

Finally, the infinite array queue is prone to livelock, which occurs when dequeuers continuously invalidate slots in which enqueuers are about to insert a new value. Enqueuers may be blocked indefinitely under this scenario.

\subsection{LCRQ and LPRQ}
LCRQ~\cite{Morrison:2013:FCQ:2442516.2442527} was the first practical queue design to demonstrate how FAA can be used efficiently. LCRQ replaces SWAP operations above with CAS. Because the buffer is finite, the same slot may be reused after wrap-around. Therefore, each slot and operation must be associated with a cycle number to determine their temporal order. Consequently, both the cycle number and the data must be updated atomically via CAS2 when a slot is claimed. LCRQ does not address the livelock problem. When an operation becomes stuck, LCRQ finalizes the corresponding ring buffer and appends a new one to Michael-Scott's~\cite{10.1145/248052.248106} queue (list) of ring buffers.

The use of CAS2 in LCRQ limits its portability across different architectures, making it difficult to use the queue in general-purpose libraries.

Another queue, LPRQ~\cite{LPRQ}, decouples the cycle number from the data, enabling a design based solely on single-width CAS while remaining competitive with LCRQ. LPRQ requires a unique token for each thread.\footnote{Our FPSQ design also assumes thread-specific support, e.g., per-thread cache, but does not require unique thread tokens.} LPRQ's authors suggest using a thread reference (e.g., java.lang.Thread), but this may not always translate well into other languages, e.g., C's \verb|pthread_self|, which returns thread-context pointers, does not guarantee uniqueness over time. That said, this is not a fundamental limitation. LPRQ could instead use globally unique, non-recyclable IDs. However, doing so would make the IDs not entirely opaque to the programmer and could therefore still impose limitations on generic libraries. For example, reserving a bit to distinguish IDs from pointers might restrict the range of admissible values. This limitation does not arise in LCRQ. Apart from this difference, LPRQ shares a limitation with LCRQ: its ring buffers are susceptible to livelock, necessitating an outer Michael-Scott queue layer.

\begin{figure}
\lstset{
    language=C,
    keywordstyle=\color{blue},
    stringstyle=\color{red},
    commentstyle=\color{gray},
    breaklines=true,
    breakatwhitespace=true,
    numbers=left,
    numberstyle=\tiny\color{gray},
    frame=tb
}
\lstset{
    language=C,
    xleftmargin=1.2em,
    framexleftmargin=1.2em,
    literate=
        {∞}{{$\infty$}}1
        {⊥}{{$\bot$}}1
        {⊤}{{$\top$}}1,
    emph={[1]enqueue, dequeue},
    emphstyle={[1]\bfseries},
    emph={[2]CAS, FAA, SWAP, Load, Store},
    emphstyle={[2]\color{olive}\bfseries},
}
\begin{minipage}{0.48\textwidth}
\begin{lstlisting}[language=C,basicstyle=\scriptsize\ttfamily,morekeywords={bool}]
void* Array[INFINITY];
int Tail = 0, Head = 0; 

void enqueue(void* p) {
  while(true) {
    int T = FAA(&Tail, 1);
    // Repeat if entry has already
    // been invalidated by dequeue
    if(SWAP(&Array[T], p) == ⊥) 
      return;
} }
\end{lstlisting}
\end{minipage}
\hfill
\begin{minipage}{0.48\textwidth}
\begin{lstlisting}[language=C,basicstyle=\scriptsize\ttfamily,morekeywords={bool},firstnumber=12]
void* dequeue() {
  while(true) {
    int H = FAA(&Head, 1);
    void* p = SWAP(&Array[H], ⊤);
    if(p != ⊥)
      return p;
    // Dequeue was ahead of enqueue
    if(Load(&Tail) <= H + 1)
      return NULL; // Empty
  }
}
\end{lstlisting}
\end{minipage}
\caption{A conceptual ``infinite array'' queue.}
\label{alg:infinite}
\end{figure}

\subsection{The SCQ Family}

\subsubsection*{SCQ}
SCQ~\cite{nikolaev:LIPIcs:2019:11335}, shown in Figure~\ref{fig:scq}, is a concurrent MPMC queue with bounded memory usage that takes a different path. While it can also use Michael-Scott queue to build unbounded queues, the key idea is to \emph{prevent} livelocks by introducing a special threshold for dequeuers. Dequeuers decrement the threshold whenever they go to another iteration. Each enqueuer resets the threshold value when it succeeds. The maximum threshold value guaranties that when it becomes less than or equal to 0 (\emph{line~\ref{line:empty}}), the queue is empty and dequeuers can terminate, thus avoiding livelock. Subsequently, an empty queue can be detected right away, as shown in line~\ref{line:threshold}.

Similarly to LCRQ and LPRQ, SCQ assumes that $k \le N$, in which $k$ is the number of threads, and $N$ is the size of the queue. To guarantee that there are always $N$ available slots, the SCQ capacity is expanded to $2N$ (line ~\ref{line:capacity}). All enqueuers after the last dequeuer will always find an available slot as long as their distance does not exceed $2N$. Consider an enqueuer that catches up to this distance and competes with dequeuers for a slot. Since $k \le N$, at most $N-1$ dequeuers will compete with this enqueuer. Therefore, the SCQ threshold is set to $2N + N - 1 = 3N - 1$ (\emph{line~\ref{line:distance}}). To avoid false sharing, SCQ remaps adjacent entries to different cache lines via a permutation function \emph{cache\_remap} (\emph{line~\ref{line:remap}}).

The ``barebones'' SCQ uses ordinary CAS and allows to retain indices, but not arbitrary pointers. To store arbitrary pointers (or data), two solutions SCQD and SCQ2 are proposed in the SCQ paper.

\subsubsection*{SCQD} 
\begin{figure}[h]
  \centering
  \includegraphics[width=.6\textwidth]{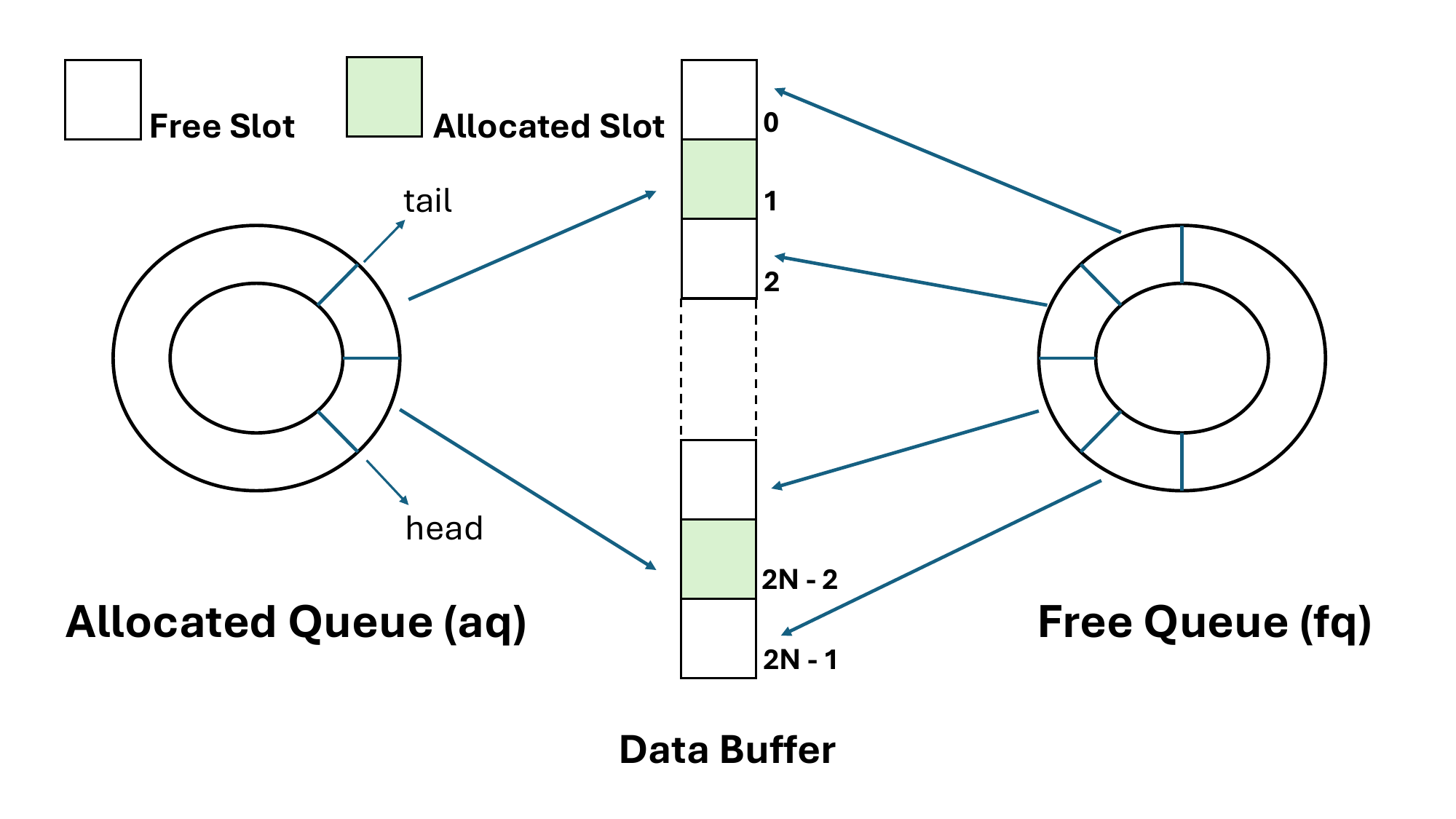}
  \caption{The structure of SCQD. Both \emph{fq} and \emph{aq} are SCQs. The indices in \emph{fq} and \emph{aq} point to slots in the data buffer.}
  \label{fig:scqd}
\end{figure}

SCQD~\cite{nikolaev:LIPIcs:2019:11335} decouples index and data operations. As shown in Figure~\ref{fig:scqd}, SCQD consists of two index SCQs and a data buffer. An SCQ, named the free queue (\emph{fq}), contains free indexes, and the other SCQ stores allocated indexes, called the allocated queue (\emph{aq}).

\begin{figure}
\lstset{
    language=C,
    basicstyle=\ttfamily\small,
    keywordstyle=\color{blue},
    stringstyle=\color{red},
    commentstyle=\color{gray},
    breaklines=true,
    breakatwhitespace=true,
    numbers=left,
    numberstyle=\tiny\color{gray},
    frame=tb,
    mathescape=true,
    escapeinside={(*}{*)},
}
\lstset{
    language=C,
        xleftmargin=1.2em,
    framexleftmargin=1.2em,
}
\begin{minipage}{0.51\textwidth}
\begin{lstlisting}[language=C,basicstyle=\scriptsize\ttfamily,morekeywords={bool}]
// 'fq' is initialized full
bool enqueue_ptr(void *ptr) {
  int index = scq_dequeue(&fq);   (*\label{line:scqd_enq_fq}*)
  if(index == EMPTY_INDEX) // Full
    return false;
  data[index] = ptr; // Pointers array(*\label{line:scqd_enq_data}*)
  scq_enqueue(&aq, index);        (*\label{line:scqd_enq_aq}*)
  return true; // Success
}
\end{lstlisting}
\end{minipage}
\begin{minipage}{0.48\textwidth}
\begin{lstlisting}[language=C,basicstyle=\scriptsize\ttfamily,morekeywords={bool},firstnumber=10]
// 'aq' is initialized empty
void *dequeue_ptr() {
  int index = scq_dequeue(&aq);   (*\label{line:scqd_deq_fq}*)
  if(index == EMPTY_INDEX) // Empty
    return NULL;
  void *ptr = data[index];        (*\label{line:scqd_deq_data}*)
  scq_enqueue(&fq, index);        (*\label{line:scqd_deq_aq}*)
  return ptr; // Success
}
\end{lstlisting}
\end{minipage}
\caption{SCQD indirection (an example with pointers).}
\label{alg:ringptr}
\end{figure}

Figure~\ref{alg:ringptr} shows the pseudocode. To enqueue, a thread retrieves an index from \emph{fq} (line~\ref{line:scqd_enq_fq}), writes the data into the corresponding slot (line~\ref{line:scqd_enq_data}), and then publishes the index into \emph{aq} (line~\ref{line:scqd_enq_aq}). To dequeue, a thread retrieves an index from \emph{aq} (line~\ref{line:scqd_deq_fq}), reads the data from the slot (line~\ref{line:scqd_deq_data}), and then returns the index to \emph{fq} (line~\ref{line:scqd_deq_aq}).

SCQD does not explicitly check whether the queue is full; if enqueue cannot pull an index from \emph{fq}, the queue is full. Together with index indirection, this enqueue condition greatly simplifies the algorithm. However, the SCQD design doubles the cost of each enqueue and dequeue operation.

\begin{figure*}
\begin{minipage}[t]{0.5\textwidth}
\lstset{
    language=C,
    keywordstyle=\color{blue},
    stringstyle=\color{red},
    commentstyle=\color{gray},
    breaklines=true,
    breakatwhitespace=true,
    numbers=left,
    numberstyle=\tiny\color{gray},
    frame=tb,
    mathescape=true,
    escapeinside={(*}{*)},
    xleftmargin=1.2em,
    framexleftmargin=1.2em,
    emph={[1]CAS, FAA, Load, Store, atomic_or},
    emphstyle={[1]\color{olive}\bfseries},
    emph={[2]catchup, enqueue},
    emphstyle={[2]\bfseries},
    emph={[3]scq_t},
    emphstyle={[3]\color{brown}\bfseries}
}
\begin{lstlisting}[language=C,basicstyle=\scriptsize\ttfamily,morekeywords={bool},firstnumber=1]
struct scq_t { 
  int head;      // Initialized to 2N
  int tail;      // Initialized to 2N
  int threshold; // To avoid livelock
  int slots[2N]; // Hold entries(*\label{line:capacity}*)
};

void catchup(scq_t *q, int tail, int head)
{
  while(!CAS(&q->tail, tail, head)) {
    head = Load(&q->head);
    tail = Load(&q->tail);
    if(tail >= head)
      break;
  }
}

void enqueue(scq_t *q, int index)
{
  while(true) {
    tail = FAA(&q->tail, 1);        (*\label{line:lp_senq}*)
    idx = cache_remap(tail mod 2N); (*\label{line:remap}*)
retry:
    entry = Load(&q->slots[idx]);
    if(cycle(entry) < cycle(tail) &&
       index(entry) == $\bot$ &&
       (isSafe(entry) || Load(&q->head) < tail)) {
      new = {cycle(tail), 1, index};
      if(!CAS(&q->entries[idx], entry, new))
        goto retry;
        
      if(Load(&q->threshold) != 3N-1)
        Store(&q->threshold, 3N-1);(*\label{line:distance}*)

      return;
    }
  }
}
\end{lstlisting}
\end{minipage}
\hfill
\begin{minipage}[t]{0.49\textwidth}
\lstset{
    language=C,
    keywordstyle=\color{blue},
    stringstyle=\color{red},
    commentstyle=\color{gray},
    breaklines=true,
    breakatwhitespace=true,
    numbers=left,
    numberstyle=\tiny\color{gray},
    frame=tb,
    mathescape=true,
    escapeinside={(*}{*)},
    xleftmargin=1.2em,
    framexleftmargin=1.2em,
    emph={[1]CAS, FAA, Load, Store, Atomic_OR},
    emphstyle={[1]\color{olive}\bfseries},
    emph={[2]dequeue},
    emphstyle={[2]\bfseries},
    emph={[3]scq_t},
    emphstyle={[3]\color{brown}\bfseries}
}
\begin{lstlisting}[language=C,basicstyle=\scriptsize\ttfamily,morekeywords={bool},firstnumber=39]
int dequeue(scq_t *q)
{
  // Check if SCQ is empty
  if(Load(&q->threshold) < 0) (*\label{line:threshold}*)
    return null;

  while(true) {
    head = FAA(&q->head, 1);
    idx = cache_remap(head mod 2N);
again:
    entry = Load(&q->slots[idx]);
    // Cycle matches => dequeue
    if(cycle(entry) == cycle(head)) {
      Atomic_OR(&q->slots[idx], {0, 0, $\bot$});
      return index(entry);
    }
    // Cycle is either older or newer
    new = {cycle(entry), 0, index(entry)};
    if(index(entry) == $\bot$)
      new = {cycle(head), isSafe(entry), $\bot$};
    if(cycle(entry) < cycle(head))
      if(!CAS(&q->slots[idx], entry, new))
        goto again;

    // Empty queue: tail behind head
    tail = Load(&q->tail);
    if(tail <= head + 1) {
      catchup(p, tail, head + 1);
      FAA(&q->threshold, -1);
      return null;
    }
    
    // Decrement to prevent blocking
    // enqueues by incessant dequeues
    if(FAA(&q->threshold, -1) <= 0) (*\label{line:empty}*)
      return null;
  }
}
\end{lstlisting}
\end{minipage}
\caption{The SCQ algorithm.}
\label{fig:scq}
\end{figure*}

\subsubsection*{SCQ2} SCQ2~\cite{nikolaev:LIPIcs:2019:11335} uses CAS2 to avoid indirection when storing arbitrary pointers. SCQ2 consists of only one internal ring buffer (with double-width entries). Therefore, it needs to explicitly check if the queue is full. SCQ2 achieves this by loading the \emph{Head} of the queue. Unfortunately, that degrades performance as  both \emph{Head} and \emph{Tail} will be accessed by enqueuers, increasing contention.

\subsection{wCQ}

Kogan and Petrank~\cite{Kogan:2012:MCF:2145816.2145835} introduced a general fast-path/slow-path technique for achieving wait-freedom: operations initially execute a lock-free fast path and switch to a wait-free fallback if a bounded number of attempts fails. However, the technique relies on CAS, which can limit scalability under contention.

wCQ, a wait-free variant of SCQ, adapts this strategy to SCQ's design. Its fast path closely follows SCQ, while operations that fail to make progress after several iterations enter a slow path. Unlike the general approach of Kogan and Petrank, wCQ's method is specialized to SCQ and avoids dynamic memory allocation. The slow path replaces FAA with \texttt{slow\_FAA}, which allows multiple threads to cooperate in advancing the head and tail counters. wCQ also requires double-width CAS (CAS2) to prevent duplicate operations on entries, making the implementation of \texttt{slow\_FAA} a central source of algorithmic complexity.

\subsection{Summary}
Table~\ref{table:comparison} characterizes FAA-based MPMC queues across different dimensions. Existing MPMC queues often have to sacrifice several items, while $FPSQ_{LF}$ and $FPSQ_{WF}$ make almost no compromises.

\addtocounter{footnote}{1}
\footnotetext{According to~\cite{YMCbug}, the YMC queue may potentially use infinite amount of memory, which violates strict lock-/wait-freedom due to a more subtle definition of this term: no thread makes progress when memory runs out.}

\begin{table*}[htbp]
\resizebox{\textwidth}{!}{%
  \begin{tabular}{lccccccc}
    \toprule
    Queue &Bounded Version &Avoids CAS2 &Avoids SMR &Lock-free & Wait-free & Arbitrary-Sized Data &Throughput \\
    \midrule
    \texttt{LCRQ~\cite{Morrison:2013:FCQ:2442516.2442527}} & \xmark & \xmark & \xmark & \cmark & \xmark & \xmark &high \\
    \texttt{LPRQ~\cite{LPRQ}} & \xmark & \cmark  & \xmark & \cmark & \xmark & \xmark &high \\
    \texttt{SCQD~\cite{nikolaev:LIPIcs:2019:11335}} & \cmark & \cmark  & \cmark  & \cmark & \xmark & \cmark &medium \\
    \texttt{SCQ2~\cite{nikolaev:LIPIcs:2019:11335}} & \cmark & \xmark  & \cmark  & \cmark & \xmark & \xmark &medium \\
    \texttt{YMC\footnotemark[\value{footnote}]~\cite{Yang:2016:WQF:2851141.2851168}}  & \xmark & \cmark & \xmark & \xmark & \xmark & \xmark &high \\
    \texttt{wCQ~\cite{nikolaev:LIPIcs:2019:11335}} & \cmark & \xmark  & \cmark  & \cmark & \cmark & \cmark &medium \\
    \textbf{$FPSQ_{LF}$ (new)}  & \textbf{\cmark} & \textbf{\cmark}  & \textbf{\cmark}  & \textbf{\cmark} & \textbf{\xmark} & \textbf{\cmark} &\textbf{high} \\
    \textbf{$FPSQ_{WF}$ (new)}  & \textbf{\cmark} & \textbf{\xmark}  & \textbf{\cmark}  & \textbf{\cmark} & \textbf{\cmark} & \textbf{\cmark} &\textbf{high} \\
    \bottomrule
  \end{tabular}
}
  \caption{Comparison of FAA-based lock-free and wait-free MPMC queues.}
    \label{table:comparison}
\end{table*}

\section{The FPSQ Algorithm}

SCQD satisfies part of the objectives. It decouples the index and data and supports arbitrary-sized data operations. SCQD does not require CAS2, which makes it portable to common architectures and programming languages. Moreover, SCQD is compatible with wait-free wCQ; simply replacing SCQ with wCQ in SCQD achieves wait-free functionality. Conversely, SCQ2 requires CAS2 and is not compatible with wCQ.

However, SCQD does not perform comparably to LCRQ and LPRQ. The main problem with SCQD compared to SCQ2 is that it requires two SCQs, which makes it nearly twice as expensive. Eliminating at least one SCQ from the performance-critical path can boost its overall performance as its cost will be dominated by a single SCQ.

Therefore, we propose a two-level index access mechanism: a fast path and a slow path to optimize SCQD. On the slow path, we introduce a small \textbf{internal SCQD} and organize indexes into batches to amortize the overhead through batch processing. On the fast path, we introduce \textbf{thread-local index caches}, allowing threads to hold small batches of indexes locally, thereby eliminating the synchronization overhead when retrieving indexes.

\subsubsection*{Slow path: internal SCQD for batched index processing}
\label{sec:slowpath}

For SCQD, when multiple enqueuers operate simultaneously in a sudden burst, the \emph{fq} becomes a hotspot of high contention. To reduce the contention when acquiring indexes, we replace \emph{fq} with an internal SCQD. The internal SCQD handles indexes in small batches called index blocks. It consists of two SCQs named the allocated index block queue (\emph{aibq}) and the free index block queue (\emph{fibq}). The elements in \emph{aibq} and \emph{fibq} point to index blocks. The main buffer of the internal SCQD is the \emph{index buffer}, which contains available index blocks.

\subsubsection*{Fast path: thread-local index cache}

\begin{figure*}[ht]
\centering

\begin{subfigure}[t]{0.49\textwidth}
    \centering
    \includegraphics[width=\linewidth]{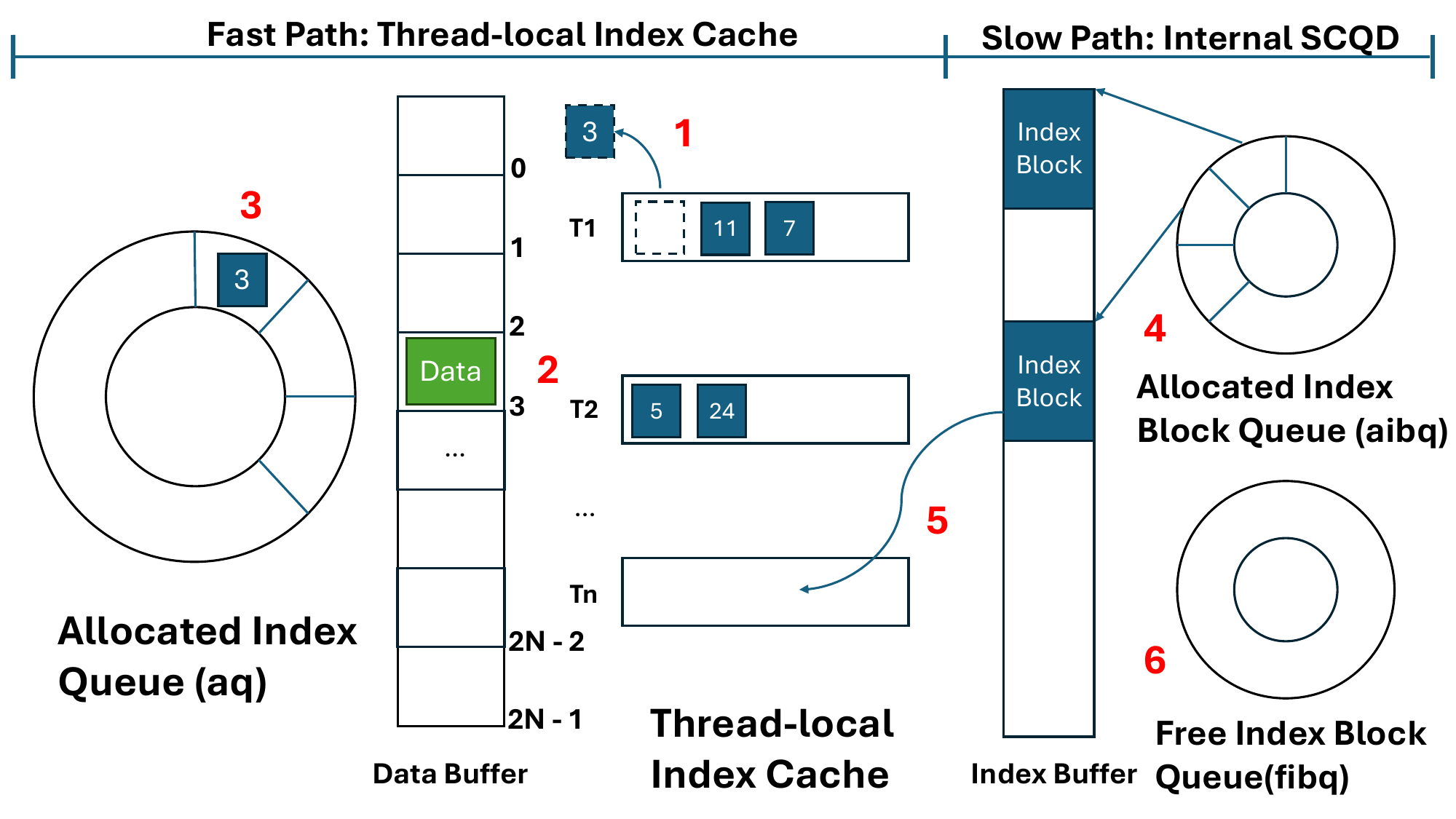}
    \caption{\textbf{FPSQ Enqueue}. When a thread enqueues a new item, it \textbf{1.} check the local index cache, if any index available, \textbf{2.} it writes item to the data buffer, \textbf{3.} inserts the index into the \emph{aq}. Otherwise, this thread \textbf{4.} retrieves a new index block index from \emph{aibq}, \textbf{5.} copy index block to local cache, \textbf{6.} inserts the index block index to \emph{fibq}, then finish step \textbf{2} and \textbf{3}.}
    \label{fig:fpsq_enqueue}
\end{subfigure}
\hfill
\begin{subfigure}[t]{0.49\textwidth}
    \centering
    \includegraphics[width=\linewidth]{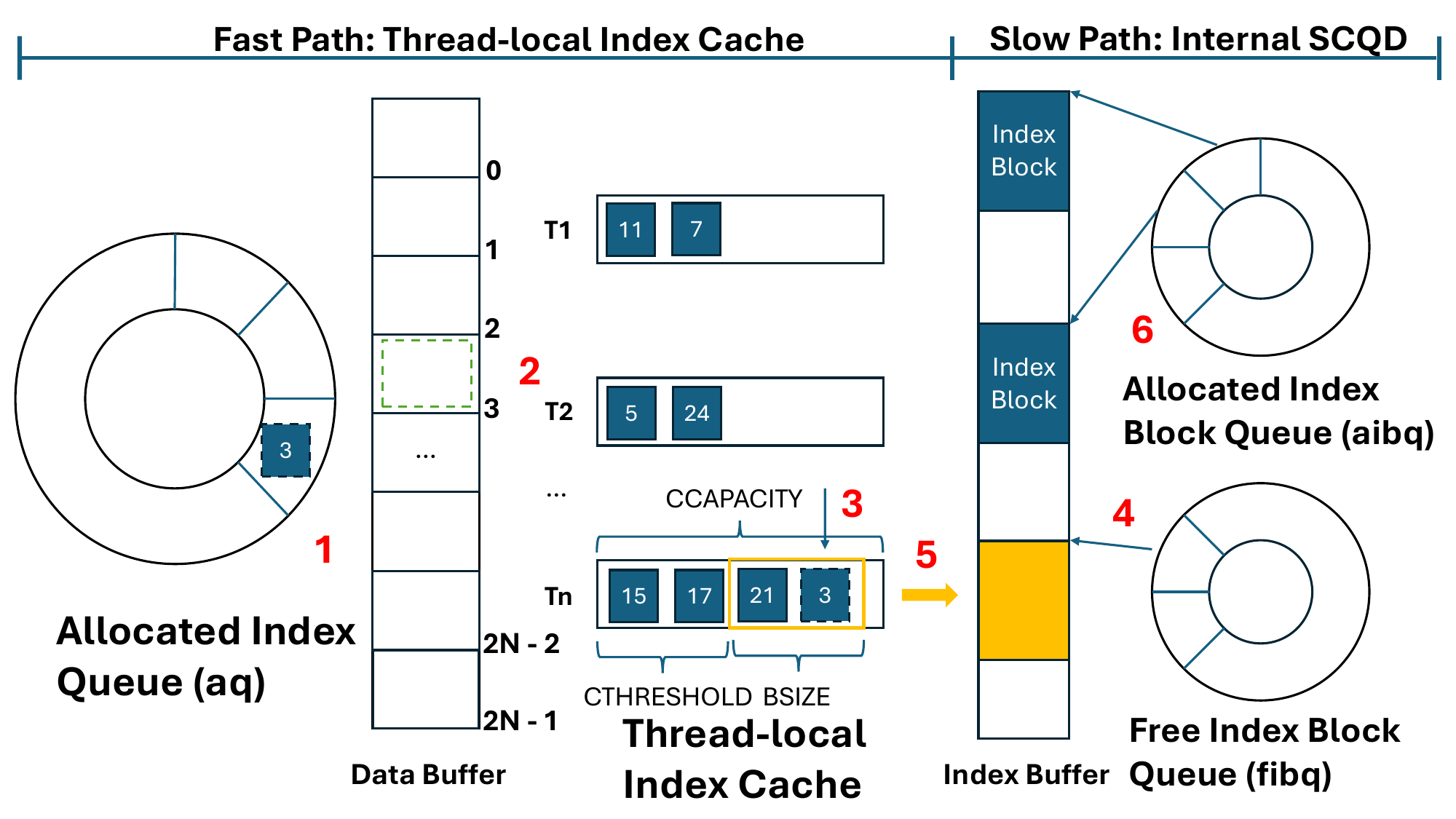}
    \caption{\textbf{FPSQ Dequeue}. When a thread dequeues, it \textbf{1.} pops an index from \emph{aq}, \textbf{2.} fetches the item from data buffer. If has not reach to the maximum number one thread can hold, the thread \textbf{3.} puts index back to local cache and finish dequeue. Otherwise, it \textbf{4.} gets an index of index block from \emph{fibq}, \textbf{5.} copies one index block back to index buffer, \textbf{6.} inserts the index of the index block to \emph{aibq}.}
    \label{fig:fpsq_dequeue}
\end{subfigure}

\caption{FPSQ Operations. }
\label{fig:fpsq}
\end{figure*}

In fast path, Each thread possesses a thread-local index cache (Figure~\ref{fig:operations}, line~\ref{line:local_cache}). Figure~\ref{fig:fpsq_dequeue} illustrates the structure of the thread-local index buffer. Each thread holds a local array with a capacity of \emph{CCAPACITY}, while the actual array size is typically smaller than \emph{CCAPACITY}. FPSQ sets a threshold \emph{CTHRESHOLD}; when the number of indexes held by a thread exceeds this threshold by one index block, the thread must return one index block to the index buffer. \emph{CTHRESHOLD} is constrained to $CTHRESHOLD + BSIZE < CCAPACITY$, where \emph{BSIZE} is the size of an index block.

\subsection{Lock-free Version: $FPSQ_{LF}$}
Lock-free and wait-free FPSQs share the same structure, as shown in Figure~\ref{fig:fpsq}. The difference is the type of index queue used. $FPSQ_{LF}$ consists of a SCQ, a data buffer, and an internal SCQD. The SCQ, named the allocated index queue (\emph{aq}), contains allocated indexes. The internal SCQD consists of \emph{aibq}, \emph{fibq}, and index buffer, as we discussed above.

\subsubsection*{Initilization.} When initializing FPSQ, since the data buffer is empty, we initialize \emph{aq} to empty (line~\ref{line:init_aq}). The internal index SCQD should be full initially, so we fill its index buffer with an ascending sequence of indexes (line~\ref{line:init_ib}), initialize \emph{aibq} as full accordingly (line~\ref{line:init_aibq}), and \emph{fibq} as empty (line~\ref{line:init_fibq}) separately.

\subsubsection*{Enqueue.} When a thread enqueues an element, it first checks its thread-local index cache. If an index is available in the cache (line~\ref{line:enq_fastpath}), the thread enters the fast path by writing the data to the queue slot corresponding to that index and then publishes the index to \emph{aq} (line \ref{line:enq_publish}). If the thread-local cache is empty, the thread falls back to the slow path (line~\ref{line:enq_slowpath}) by retrieving an index of an index block from \emph{fibq}, copying the index block from the \emph{index buffer} to the thread-local cache, and then inserting the newly obtained index block into \emph{aibq}. \textbf{The slow path workflow in the FPSQ enqueue function is analogous to the internal SCQD dequeue.} After that, the cache is refilled, and an element index can be retrieved from the thread-local cache. 

\subsubsection*{Dequeue.} A thread first dequeues an index from \emph{aq}, places it in the thread-local cache, and invalidates the corresponding queue slot. If the thread-local cache is not full, i.e., does not exceed the threshold by one block, the dequeue finishes in the fast path and returns (line~\ref{line:deq_fastpath}). Otherwise, it goes to the slow path (line~\ref{line:deq_slowpath}), retrieves an index from \emph{aibq}, copies it to the index buffer, and then places the index into \emph{fibq}. \textbf{The slow path workflow in the FPSQ dequeue is analogous to the internal SCQD enqueue.}

\begin{figure*}
\begin{minipage}[t]{0.5\textwidth}
\lstset{
    language=C,
    basicstyle=\ttfamily\small,
    keywordstyle=\color{blue},
    stringstyle=\color{red},
    commentstyle=\color{gray},
    breaklines=true,
    breakatwhitespace=true,
    numbers=left,
    numberstyle=\tiny\color{gray},
    frame=tb,
    escapeinside={(*}{*)},
    xleftmargin=1.2em,
    framexleftmargin=1.2em,
    emph={[1]scq_enqueue, scq_dequeue},
    emphstyle={[1]\color{red!60!brown}\bfseries},
    emph={[2]fetch_from_local_cache, copy_index_block_to_cache, put_to_local_cache, copy_overflow_indices_to_index_buffer, reset_local_index_count},
    emphstyle={[2]\bfseries},
    emph={[3]fpsq_t},
    emphstyle={[3]\color{orange}\bfseries},
    emph={[4]scq_t},
    emphstyle={[4]\color{brown}\bfseries}
}
\begin{lstlisting}[language=C,basicstyle=\scriptsize\ttfamily,morekeywords={bool}]
// Thread-local index cache
int local_idx_cache[NTHREAD][CCAPACITY]; (*\label{line:local_cache}*)
int local_idx_count[NTHREAD] = { 0 };
// Thread ID
thread_local unsigned int tid;

// aibq, fibq, and index buffer (ibuf)
// form the internal SCQD.
struct fpsq_t {
  scq_t aq;   // Allocated index queue
  scq_t aibq; // Allocated index block queue
  scq_t fibq; // Free index block queue
  int ibuf[2N];  // Index buffer     (*\label{line:index_buffer}*)
  void *val[2N]; // Data buffer
};

// Fetch one index from local cache
int fetch_from_local_cache() {
  int idx = --local_idx_count[tid];
  return local_idx_cache[tid][idx];
}

void copy_index_block_to_cache(fpsq_t *q, int bidx) {
  memcpy(local_idx_cache[tid], &q->ibuf[bidx * BSIZE], BSIZE * sizeof(int));
}

// Put one index to local cache
void put_to_local_cache(int index) {
  int idx = local_idx_count[tid]++;
  local_idx_cache[tid][idx] = index; 
}

void copy_overflow_indices_to_index_buffer(
    fpsq_t *q, int bidx) {
  memcpy(&q->ibuf[bidx * BSIZE],
      &local_idx_cache[tid][CTHRESHOLD], BSIZE * sizeof(int));
}

// Reset local index count to CTHRESHOLD
void reset_local_index_count() {
  local_idx_count[tid] = CTHRESHOLD;
}

\end{lstlisting}
\end{minipage}
\hfill
\begin{minipage}[t]{0.48\textwidth}
\lstset{
    language=C,
    basicstyle=\ttfamily\small,
    keywordstyle=\color{blue},
    stringstyle=\color{red},
    commentstyle=\color{gray},
    breaklines=true,
    breakatwhitespace=true,
    numbers=left,
    numberstyle=\tiny\color{gray},
    frame=tb,
    escapeinside={(*}{*)},
    xleftmargin=1.2em,
    framexleftmargin=1.2em,
    emph={[1]scq_enqueue, scq_dequeue},
    emphstyle={[1]\color{red!30!brown}\bfseries},
    emph={[2]queue_init, enqueue, dequeue},
    emphstyle={[2]\bfseries},
    emph={[3]fpsq_t},
    emphstyle={[3]\color{orange}\bfseries},
    emph={[4]scq_t},
    emphstyle={[4]\color{brown}\bfseries}
}
\begin{lstlisting}[language=C,basicstyle=\scriptsize\ttfamily,morekeywords={bool},firstnumber=43]
void queue_init(fpsq_t *q) {
  init_scq_empty(&q->aq);   (*\label{line:init_aq}*)
  init_scq_empty(&q->fibq); (*\label{line:init_fibq}*)
  init_scq_full(&q->aibq);  (*\label{line:init_aibq}*)
  // Initialize index buffer as full
  q->ibuf[0:2N]=[0:2N];     (*\label{line:init_ib}*)
}

bool enqueue(fpsq_t *q, void *val) {
  // No available index in the local cache
  if(local_idx_count[tid] <= 0) {
    // Retrieve index block as 
    // internal SCQD dequeue, copy
    // it to the local cache
    int bidx = scq_dequeue(&q->aibq);   (*\label{line:enq_slowpath}*)
    if (bidx == EMPTY_INDEX)
      return false; // full queue
    copy_index_block_to_cache(q, bidx); (*\label{line:enq_fetch}*)
    scq_enqueue(&q->fibq, bidx);
    reset_local_index_count();
  }
  int idx = fetch_from_local_cache(); (*\label{line:enq_fastpath}*)
  q->val[idx] = val;
  scq_enqueue(&q->aq, idx); (*\label{line:enq_publish}*)
  return true; // success
}

void *dequeue(fpsq_t *q) {
  int idx = scq_dequeue(&q->aq);
  if (idx == EMPTY_INDEX)
    return NULL; // empty queue         (*\label{line:deq_empty}*)
  void *val = q->val[idx];
  put_to_local_cache(idx);              (*\label{line:deq_fastpath}*)
  if (local_idx_count[tid] >= CTHRESHOLD + BSIZE) {
    // Returns index block as
    // internal SCQD enqueue
    int bidx = scq_dequeue(&q->fibq);   (*\label{line:deq_slowpath}*)
    copy_overflow_indices_to_
            index_buffer(q, bidx);
    reset_local_index_count();
    scq_enqueue(&q->aibq, bidx);
  }
  return val; // success
}


\end{lstlisting}
\end{minipage}
\caption{The lock-free FPSQ algorithm. The data type in this example is pointers. For wait-free FPSQ, replace all \emph{scq\_*} functions (makred in red) with corresponding \emph{wcq\_*} functions, and claim \emph{aq}, \emph{aibq} and \emph{fibq} as wcq\_t type.}
\label{fig:operations}
\end{figure*}

\subsection{Wait-free Version: $FPSQ_{WF}$}
The overall structure of $FPSQ_{WF}$ and $FPSQ_{LF}$ is the same. The difference lies in the index queue type, where $FPSQ_{LF}$ uses SCQs as its index queue and $FPSQ_{WF}$ uses wCQs. To build $FPSQ_{WF}$, we can simply claim index queues (\emph{aq}, \emph{aibq}, \emph{fibq}) as wCQ type and replace \emph{scq\_*} functions with \emph{wcq\_*} functions in Figure~\ref{fig:operations}.

\subsection{Dynamic Thread Management}
Most algorithms that use thread-local state assume that the number of threads remains fixed throughout the lifetime of a data structure. Although this assumption is reasonable in many settings, it may not hold in programming-language runtimes and frameworks that manage threads dynamically. We therefore consider how FPSQ can support thread creation and termination.

We first assume that threads terminate gracefully rather than crashing unexpectedly. An abrupt termination may leak memory in general and make our thread-local cache entries inaccessible in particular. We also assume that thread creation and termination do not occur so frequently that their overhead dominates the cost of queue operations.

When a thread terminates voluntarily, its thread-local cache must be reclaimed so that its entries remain available to other threads. We propose the following protocol. First, we introduce an additional SCQ instance, \emph{exit\_Q}, to hold indices released by terminating threads. Second, a thread invokes \verb|queue_thread_exit| before termination. If its thread-local cache is \emph{complete}, the cache can be returned to \emph{fibq} as a unit. Otherwise, the thread transfers its cached indices individually to \emph{exit\_Q}. Third, when a thread starts, it invokes \verb|queue_thread_init| to initialize its thread-local cache. The function attempts to retrieve up to \verb|BSIZE| indices from \emph{exit\_Q} and initializes the cache with the indices successfully retrieved.

This protocol allows thread-local cache entries to be reused across successive thread lifetimes. Under the assumption that each thread holds at most \verb|BSIZE| entries, the size of \emph{exit\_Q} is bounded by maximum the number of active threads multiplied by \verb|BSIZE|, irrespective of how many unique threads were created during lifetime of the program.

\section{The LFPSQ Algorithm}

We further propose an unbounded FPSQ, called LFPSQ. Similar to LCRQ, LFPSQ organizes FPSQ at a higher layer into a form of linked list. The tricky part is that a straightforward approach would require us to always drain the thread-local cache before closing the ring buffer. That would, in turn, require multiple \emph{exit\_Q}, as discussed previously.

We solve this problem by observing that only the last active ring buffer need to be properly managed with respect to thread-local cache. All preceding ring buffers are already ``closed'', making it irrelevant what happens with available thread-local indices for these ring buffers. However, we do still need to identify properly which ring buffer our thread-local cache belongs to. We track the unique (monotonically increasing) version of the currently active queue node to ensure that the version of the queue node being operated on is consistent with the version used in the local index cache. Figure~\ref{fig:lfpsq} describes the LPSQ algorithm. 

\begin{figure}[h]
  \centering
  \includegraphics[width=.8\textwidth]{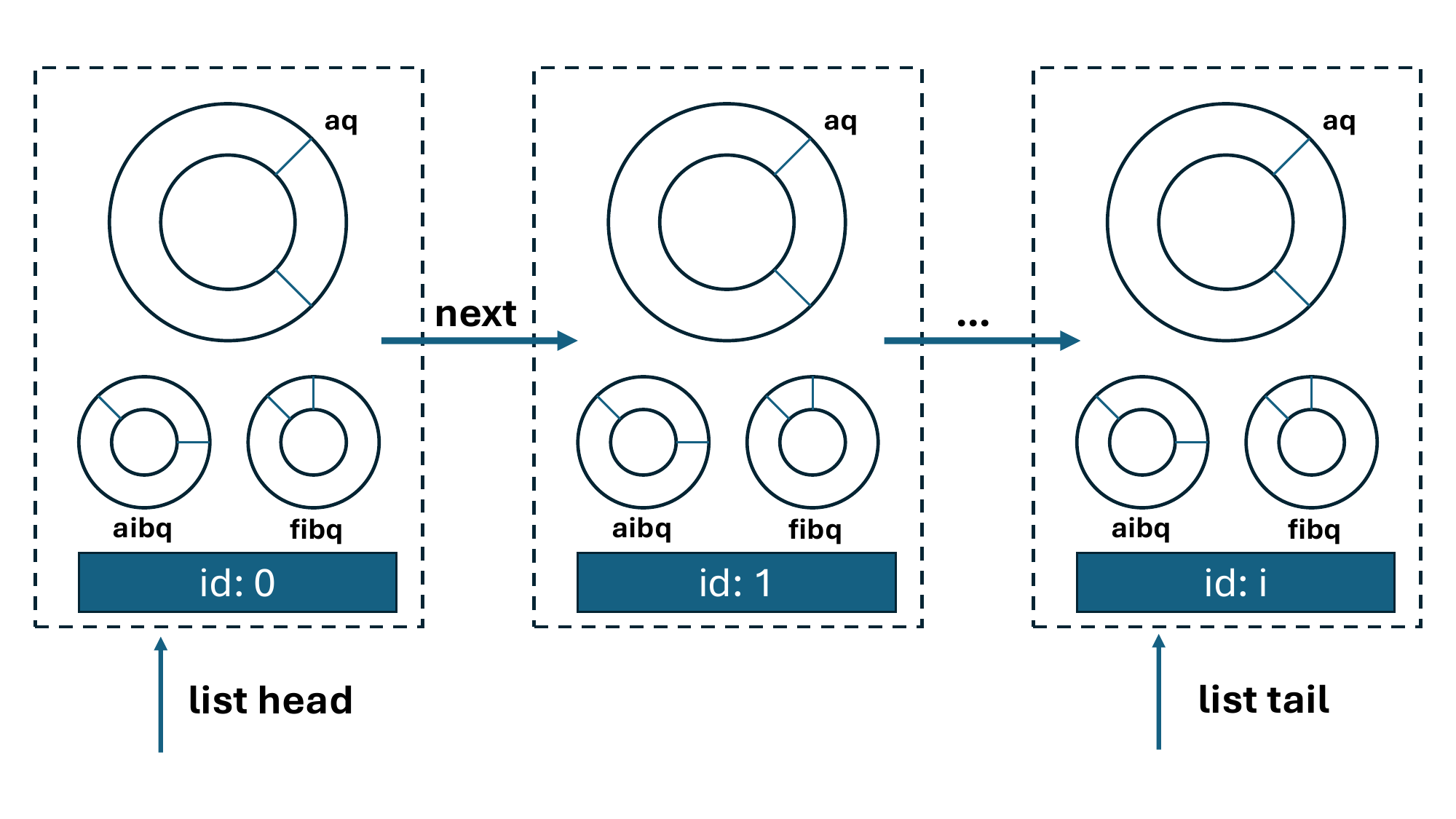}
  \caption{The high-level LFPSQ is a linked list, where each node is an FPSQ. The LFPSQ maintains two pointers, one pointing to the head and the other to the tail of the FPSQ node. Each FPSQ node maintains an id field, and a thread-local index cache also maintains an id field. When a thread inserts into an FPSQ node, it must ensure that the thread's local cache id matches the FPSQ node's value.}
  \label{fig:unbounded}
\end{figure}

\subsubsection*{LFPSQ Enqueue} A thread protects the current tail node with a hazard pointer (line~\ref{line:enqueue_hzdptr}) and checks whether it already has a successor; if so, the node is closed, and the thread helps advance the queue's tail pointer before retrying (line~\ref{line:enqueue_help}). Otherwise, it consults a thread-local cache of free indices tagged with the identifier of the node from which it was last filled. A mismatch between this tag and the tail node's own identifier indicates that the cache was filled from an earlier, now-superseded node and is discarded (line~\ref{line:enqueque_stale_cache}) before a fresh block is drawn from the node's \emph{aibq}. The thread takes one index from its (possibly just-refilled) cache, stores the element at that slot, and publishes the index into the node's \emph{aq} (line~\ref{line:enqueue_success}). This step fails only if the \emph{aibq} is exhausted or \emph{aq}'s tail has already been closed by a concurrent dequeuer (line~\ref{line:enqueue_fail}); in either case, the enqueuer allocates a new node, writes the element into it directly, and links it as the tail's successor with a single compare-and-swap, retrying the whole operation if it loses that race (line~\ref{line:enqueue_newnode}-line~\ref{line:enqueue_retry}).

\subsubsection*{LFPSQ Dequeue} A thread protects the current head node with a hazard pointer (line~\ref{line:dequeue_hzdptr}) and attempts to remove an index from its data buffer. On success, it reads the stored value and, provided the node has not since acquired a successor, returns the index to its local cache under the same identifier-based tagging used on the enqueue side, flushing a full block back to the index buffer once the cache exceeds a threshold (line~\ref{line:dequeue_success}); an index drawn from a node that has already been superseded by the thread's own more recent activity is discarded rather than cached, since it belongs to a node that will never be enqueued into again. When the head node is found empty and already closed to further enqueues, the dequeuer seals it by setting the low bit of the data buffer's own tail counter (line~\ref{line:dequeue_close}) -- which causes any scq\_enqueue call still in flight on that node to fail -- and makes one further attempt to drain it (line~\ref{line:dequeue_drain}). If that attempt also finds the ring empty, the dequeuer advances both the queue's head and tail pointers past the exhausted node and retires it through the hazard-pointer scheme, ensuring no other thread can later dereference it (line~\ref{line:dequeue_movetail}-line~\ref{line:dequeue_retry}). 

\begin{figure*}
\begin{minipage}[t]{0.48\textwidth}
\lstset{
    language=C,
    keywordstyle=\color{blue},
    stringstyle=\color{red},
    commentstyle=\color{gray},
    breaklines=true,
    breakatwhitespace=true,
    numbers=left,
    numberstyle=\tiny\color{gray},
    frame=tb,
    mathescape=true,
    escapeinside={(*}{*)},
    xleftmargin=1.2em,
    framexleftmargin=1.2em,
    emph={[1]CAS, FAA, Load, Store, atomic_or},
    emphstyle={[1]\color{olive}\bfseries},
    emph={[2]enqueue, try_enqueue, try_dequeue},
    emphstyle={[2]\bfseries},
    emph={[3]fpsq_t, lfpsq_t},
    emphstyle={[3]\color{brown}\bfseries}
}
\begin{lstlisting}[language=C,basicstyle=\scriptsize\ttfamily,morekeywords={bool},firstnumber=1]
struct lfpsq_t {
  fpsq_t *head;   // The head FPSQ node
  fpsq_t *tail;   // The tail FPSQ node
};
thread_local hazard_ptr *hp;
thread_local int local_cache_id;

// The try_enqueue function is almost 
// identical to fpsq enqueue, the only 
// difference is that it will exit 
// if the queue node is closed
bool try_enqueue(fpsq_t *q, void *val) {
  // The same with fpsq enqueue in Figure 6
  // line 52-65
  ...
  scq_enqueue_with_closeness_check(
      &q->aq);
  return true; // success
}

bool try_dequeue(fpsq_t *q, void **rval) {
  int idx = scq_dequeue_with_closeness_check(
      &q->aq);
  if (idx == EMPTY_INDEX)
    return false; // empty queue
  *rval = q->val[idx];
  // The cache belongs to a node further
  // ahead; this index is from an older,
  // dying node and cannot be mixed into
  // it. Drop it
  if(q->id < local_cache_id)
    return true;
  // The cache is the stale one, flush it
  // and update local cache id
  if(q->id > local_cache_id) {
    reset(local_cache, q->id);
  }
  
  // Normal dequeue process as fpsq
  // dequeue in Figure 6 line 75-84
  ...
  return true; // success
}

void enqueue(lfpsq_t *lq, void *val) {
  while(true) {
    // Protect current tail with hazard
    // pointer
    tail = hazard_ptr_set(&lq->tail, &hp); (*\label{line:enqueue_hzdptr}*)
    next = Load(&tail->next);
    // Tail lags behind; help it catch up
    // before trying anything else
    if(next != NULL) {
      CAS(&lq->tail, &tail, next); (*\label{line:enqueue_help}*)
      continue;
    }
    // Any mismatch means the cache is the
    // stale one, flush it before refill
    if(local_cache_id != tail->id) {
      reset(local_cache, tail->id); (*\label{line:enqueque_stale_cache}*)
    }
\end{lstlisting}
\end{minipage}
\hfill
\begin{minipage}[t]{0.48\textwidth}
\lstset{
    language=C,
    keywordstyle=\color{blue},
    stringstyle=\color{red},
    commentstyle=\color{gray},
    breaklines=true,
    breakatwhitespace=true,
    numbers=left,
    numberstyle=\tiny\color{gray},
    frame=tb,
    mathescape=true,
    escapeinside={(*}{*)},
    xleftmargin=1.2em,
    framexleftmargin=1.2em,
    emph={[1]CAS, FAA, Load, Store, Atomic_OR},
    emphstyle={[1]\color{olive}\bfseries},
    emph={[2]dequeue, node_close},
    emphstyle={[2]\bfseries},
    emph={[3]fpsq_t, lfpsq_t, scq_t},
    emphstyle={[3]\color{brown}\bfseries}
}
\begin{lstlisting}[language=C,basicstyle=\scriptsize\ttfamily,morekeywords={bool},firstnumber=62]
    // Exit if enqueue to current queue
    // node succeed
    if(try_enqueue(tail, val))
      break;  (*\label{line:enqueue_success}*)
    // Full, or closed by a dequeuer.
    // Either way tail has moved on
    next = Load(&tail->next);   (*\label{line:enqueue_fail}*)
    if(next != NULL)
      continue;
    // Allocate new node and link to the
    // high-level list
    node = node_new();  (*\label{line:enqueue_newnode}*)
    expected = NULL;
    if(CAS(&tail->next, &expected, node) {
      expected = tail;
      CAS(&lq->tail, &expected, node);
      continue;       (*\label{line:enqueue_retry}*)
    }
    // Lost the race for tail->next;
    // the node was never published
    node_free(node);
  }
  hazard_ptr_clear(&hp);
}


void node_close(scq_t *q) {
  Atomic_OR(&q->tail, 1);
}


void *dequeue(lfpsq_t *lq)
{
  val = EMPTY;
  while(true) {
    head = hazard_ptr_set(&lq->head, &hp); (*\label{line:dequeue_hzdptr}*)
    if(try_dequeue(head, &val))
      break;  (*\label{line:dequeue_success}*)
    next = Load(&head->next);
    if(next == NULL) {
      val = EMPTY;
      break;
    }

    // Head has a successor: seal it, then
    // drain whatever is left in it.
    node_close(head);   (*\label{line:dequeue_close}*)
    if(try_dequeue(head, &val)) (*\label{line:dequeue_drain}*)
      break;
    // Move tail past head before head is
    // retired, so no enqueuer can reach it
    // through lq->tail.
    expected = head;     (*\label{line:dequeue_movetail}*)
    CAS(lq->tail, &expected, next);
    expected = head;
    if(CAS(lq->head, &expected, next) {
      hazard_ptr_retire(&hp, head);
    }    (*\label{line:dequeue_retry}*)
  }
  hazard_ptr_clear(&hp);
  return val;
}
\end{lstlisting}
\end{minipage}
\caption{The LFPSQ algorithm.}
\label{fig:lfpsq}
\end{figure*}

\section{Correctness}

\begin{theorem}
        $FPSQ_{LF}$ is lock-free.
\end{theorem}

\begin{proof}
        The SCQ paper~\cite{nikolaev:LIPIcs:2019:11335} has provided the arguments for the threshold value, which makes each individual SCQ ring buffer lock-free. All operations on the local index cache have a time complexity of $O(1)$.        
        No assumptions for each individual ring buffer are violated, e.g., the number of elements that will ever be inserted to \emph{aq} is still bounded by the total number of data elements, as in the original SCQ algorithm. Therefore, $FPSQ_{LF}$ is lock-free. 
\end{proof}

\begin{theorem}
    $FPSQ_{WF}$ is wait-free.
\end{theorem}

\begin{proof}
    wCQ\cite{wcq} is proved to be wait-free, i.e., \emph{wcq\_enqueue} and \emph{wcq\_dequeue} in wCQ can be completed in a finite number of steps. Likewise, all operations on the local index cache have a time complexity of $O(1)$. As the enqueue/dequeue of $FPSQ_{WF}$ is a combination of \emph{wcq\_enqueue}, \emph{wcq\_dequeue}, and local index cache operations, it will be finished in a finite number of steps. Therefore, $FPSQ_{WF}$ is wait-free.
\end{proof}

\begin{theorem}
    FPSQ's memory bound is better than that of SCQD, LCRQ, or LPRQ for block size $B\ge4$.
\end{theorem}

\begin{proof}

    Let $N$ be the maximum number of elements.
    FPSQ's total size is dominated by \emph{aq}, \emph{val}, and \emph{ibuf} (Figure~\ref{fig:operations}), which are of $O(2N)$, $O(N)$, and $O(N)$ sizes correspondingly. \emph{abiq} and \emph{fbiq} are $O(2N/BSIZE)$ sizes. So the total memory usage of FPSQ is $O(2N + N + N + 2N/BSIZE \times 2) = O((4 + 4 / BSIZE)N$. Assuming the blocks contain at least 4 elements, i.e., $BSIZE \ge 4$, the worst case is $O(5N)$. For very large blocks, the worst case will be approaching $O(4N)$.

    Compare this bound to SCQD, which consists of \emph{aq}, \emph{fq}, and \emph{val}: $O(2N + 2N + N) = O(5N)$.
    
    LCRQ and LPRQ use two words per entry in the ideal case. However, their bound is worse: due to livelock, they may prematurely ``finalize'' ring buffers. In the worst case, each of their ring buffers in the list will contain just one entry~\cite{nikolaev:LIPIcs:2019:11335}. Assuming that the size of one CRQ/PRQ node is $R$, and $n_{enq}$ enqueuers are blocked by the livelocks and close each node. As the number of threads $k \le N$, there are most $n_{enq} = N - 1$ enqueuers. So the worst case memory usage of LCRQ/LPRQ can be $O(RN - R))$. Normally, $R >> 8$. 
\end{proof}

\subsubsection*{Minimum index block queue size.} To prove the linearizability of FPSQ, we introduce the minimum index block queue size condition: if a thread can hold at most $M$ index blocks, when the number of threads is $k$, the size of the index block queue must be at least $kM$ to prevent threads from being blocked by other threads holding all the indexes.

\begin{theorem}
    $FPSQ_{LF}$ and \emph{$FPSQ_{WF}$} are linearizable.
\end{theorem}

\begin{proof}
    The linearizability is maintained by the \emph{aq}. When enqueuing, the new item is published by the time the producer enqueues the allocated index into the \emph{aq}. The item is visible to consumers only after its index is enqueued into the allocated queue. So, the operation sequence is linearly mapped to the sequence in the allocated queue.

\subsubsection*{Linearization Points.} To formally prove the linearizability, we construct a sequential history \emph{H}. We provide linearization points as follows:

\textbf{Successful enqueues.} We attach successful enqueues to \emph{H} on their last FAA on \emph{Tail} in SCQ (line ~\ref{line:lp_senq}), where they obtain an ascending sequence. This happens when FPSQ calls the \emph{scq\_enqueue} on \emph{aq} (line \ref{line:enq_publish}).

\textbf{Unsuccessful enqueues.} The linearization point of unsuccessful enqueues is when they observe that there is no available index, either from the thread-local index cache (line ~\ref{line:enq_fastpath}) or from \emph{aibq} (line ~\ref{line:enq_slowpath}). As \emph{aibq} and \emph{fibq} are both SCQs, they satisfy the SCQ's assumption of thread numbers. The minimum index block queue size condition guaranties that one thread can always get a new index even if all other threads hold full local index caches. As long as one thread has an available index, it can successfully insert it to \emph{aq}. So we linearize it as it observes that \emph{aq} is full.

\textbf{Successful dequeues.} For each successful dequeue $deq$, we attach it right after the enqueue $enq$ which fits condition $index(deq)=index(enq)$ in the sequential history \emph{H}, where $index(op)$ indicates the slot index that an operation \emph{op} acquires.

\textbf{Unsuccessful dequeues.} We linearize unsuccessful dequeues to the point where they find the queue is empty (line ~\ref{line:deq_empty}).

\subsubsection*{Sequential History} Based on the above linearization points, we can construct the sequential history \emph{H} for FPSQ. Successful enqueues and dequeues are linearized by the ascending sequence that these enqueues obtain by performing FAA on the \emph{Tail} of \emph{aq}. Unsuccessful enqueues observe that \emph{aibq} is empty, which is equivalent to \emph{aq} being full as we discussed. So we linearize them as \emph{aq} is full and append them after successful enqueues in \emph{H}. Unsuccessful dequeues occur when \emph{aq} is empty, where $Head \ge Tail$, and successful dequeues with lower \emph{Tail} have been linearized to their corresponding enqueues. By constructing the sequential history, we prove that FPSQ is linearizable.

\subsubsection*{Queue Fullness Condition} Like the original SCQD algorithm, FPSQ cannot detect that ring buffer is ``full'' precisely. However, the queue will be at least $(N-M+1)$ entries full prior to hitting this condition, where $N$ is the maximum number of elements and $M$ is the number of concurrent threads. Arguably, LCRQ/LPRQ do not have any ``fullness'' condition at all (unbounded queues), which is also feasible with FPSQ when using a list of ring buffers. 

\end{proof}

\section{Evaluation}

\subsection{Environment Setup}
\subsubsection*{Hardware.} All benchmark experiments are performed on an AMD EPYC~9754 (3.1~GHz) server with 128 cores and 256 hardware threads (via hyperthreading), 384~GiB of RAM, and 1~NUMA node.

\subsubsection*{Software.} We use Ubuntu 22.04.5 LTS with Linux v6.8.0. We adopt and modify the benchmark from~\cite{Yang:2016:WQF:2851141.2851168,nikolaev:LIPIcs:2019:11335,wcq}. We use jemalloc v5.3.1~\cite{jemalloc} memory allocator for its better performance. All tests are executed for ten million iterations multiple times, and the average is taken when the coefficient of variation of elapsed time for at least 5 continuous iterations is less than 0.01. In all tests, each thread is bound to a separate core and operates on the same concurrent queue.

\subsection{Implementation Details}
In our experiments, we set the size of all ring buffers to 4MB, the size that was used in past evaluations~\cite{Yang:2016:WQF:2851141.2851168,wcq,nikolaev:LIPIcs:2019:11335}. We set the size of a single index block $BSIZE$ to 16, the threshold for returning an index block $CTHRESHOLD$ to 16, which is equal to one $BSIZE$, and the local cache capacity $CCAPACITY$ to 256. Since we are using 256 hardware threads, and one thread holds a maximum of $CTHRESHOLD + BSIZE$ indices, we need at least $256 \times 32 = 8192$ slots for FPSQ. For DFAA, we use 6 aggregators as in the original paper~\cite{DFAA}, and the refresh step of Epoch-based Reclamation is 16.

\subsection{Benchmarks}

\subsubsection*{General Comparison} In the \emph{enqueue - dequeue} (pairwise) benchmark, each thread performs one enqueue followed by one dequeue. In the \emph{enqueue 50\% - dequeue 50\%} (halfhalf) test, threads are evenly divided into two groups: one group performs one enqueue, and the other group performs one dequeue. Two additional tests aim to evaluate the performance of consecutive operations. The \emph{2 enqueues - 2 dequeues} tests involves two consecutive enqueues followed by two dequeues. In the \emph{2 enqueues 50\% - 2 dequeues 50\%} test, one group of threads performs two enqueues, and the other group performs two consecutive dequeues. 

To evaluate the performance of the lock-free queues, we compare $FPSQ_{LF}$ against the state-of-the-art lock-free MPMC queue LCRQ~\cite{Morrison:2013:FCQ:2442516.2442527}, its portable variant LPRQ~\cite{LPRQ}, as well as SCQD~\cite{nikolaev:LIPIcs:2019:11335}, and SCQ2~\cite{nikolaev:LIPIcs:2019:11335}. For the wait-free queue, we use wCQD~\cite{wcq} and the YMC queue~\cite{Yang:2016:WQF:2851141.2851168} as a comparison with the wait-free variant $FPSQ_{WF}$.

\begin{figure*}[ht]
\centering

\begin{subfigure}{0.48\textwidth}
    \centering
    \includegraphics[width=\linewidth]{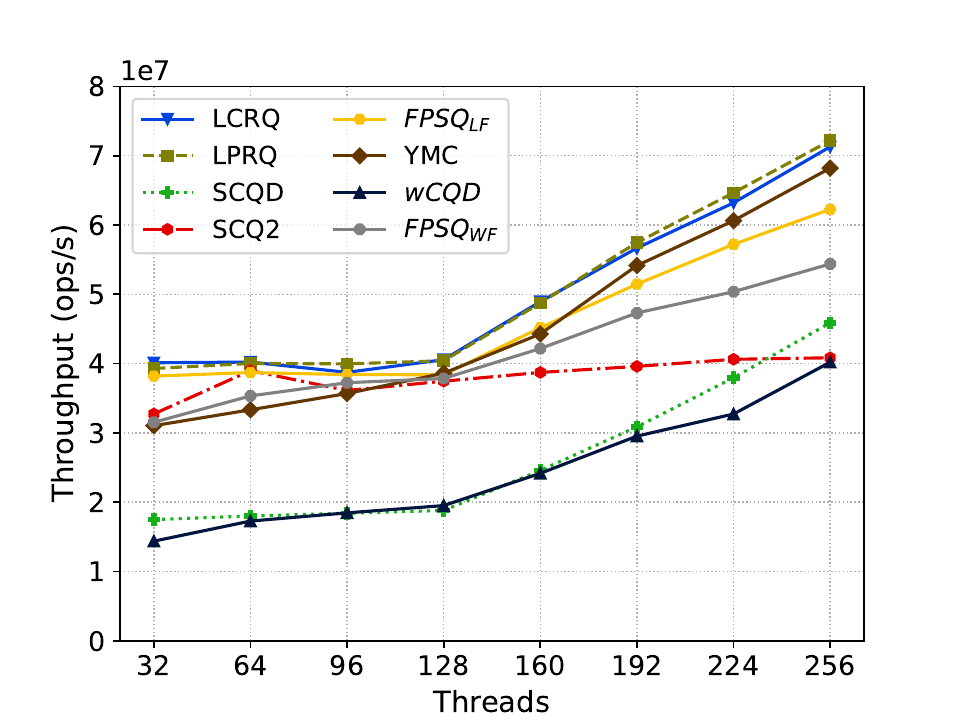}
    \caption{Enqueue - dequeue (pairwise)}
    \label{fig:benchmark_pairwise}
\end{subfigure}
\hfill
\begin{subfigure}{0.48\textwidth}
    \centering
    \includegraphics[width=\linewidth]{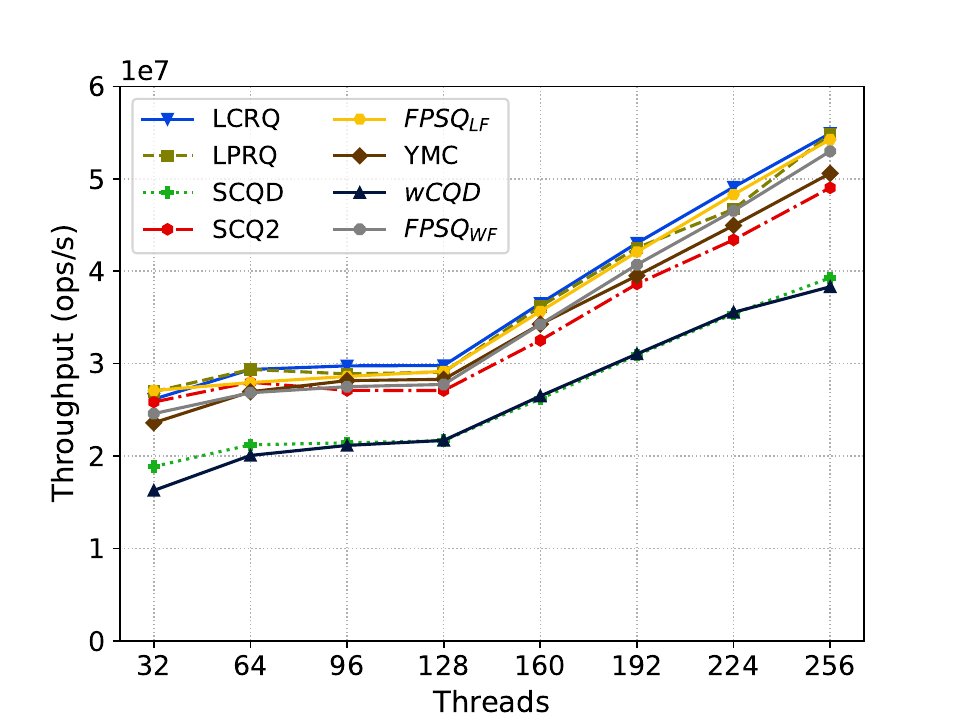}
    \caption{2 enqueues - 2 dequeues}
    \label{fig:benchmark_pairwise2}
\end{subfigure}
\vspace{0.2em}

\begin{subfigure}{0.48\textwidth}
    \centering
    \includegraphics[width=\linewidth]{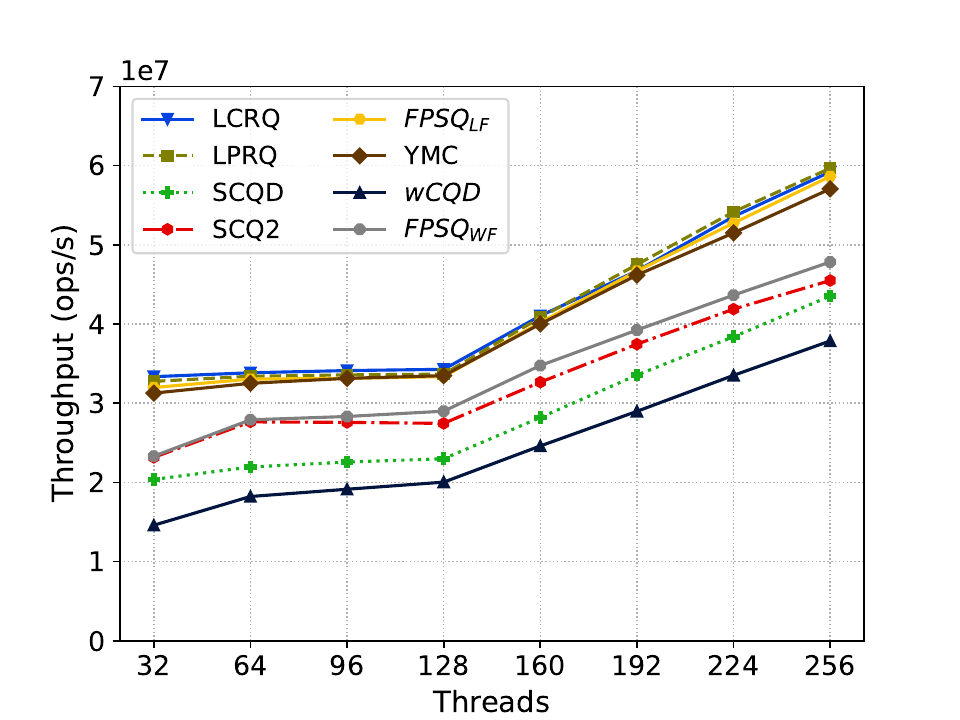}
    \caption{Enqueue 50\% - dequeue 50\% (halfhalf)}
    \label{fig:benchmark_halfhalf}
\end{subfigure}
\hfill
\begin{subfigure}{0.48\textwidth}
    \centering
    \includegraphics[width=\linewidth]{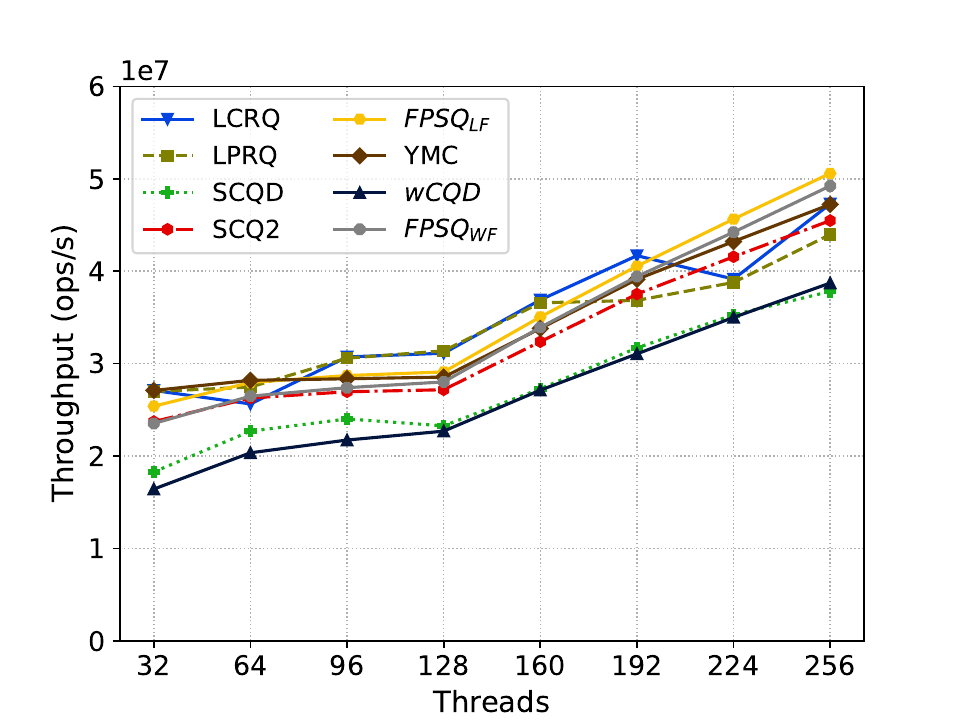}
    \caption{2 enqueues 50\% - 2 dequeues 50\%}
    \label{fig:benchmark_halfhalf2}
\end{subfigure}
\vspace{0.2em}

\begin{subfigure}{0.48\textwidth}
    \centering
    \includegraphics[width=\linewidth]{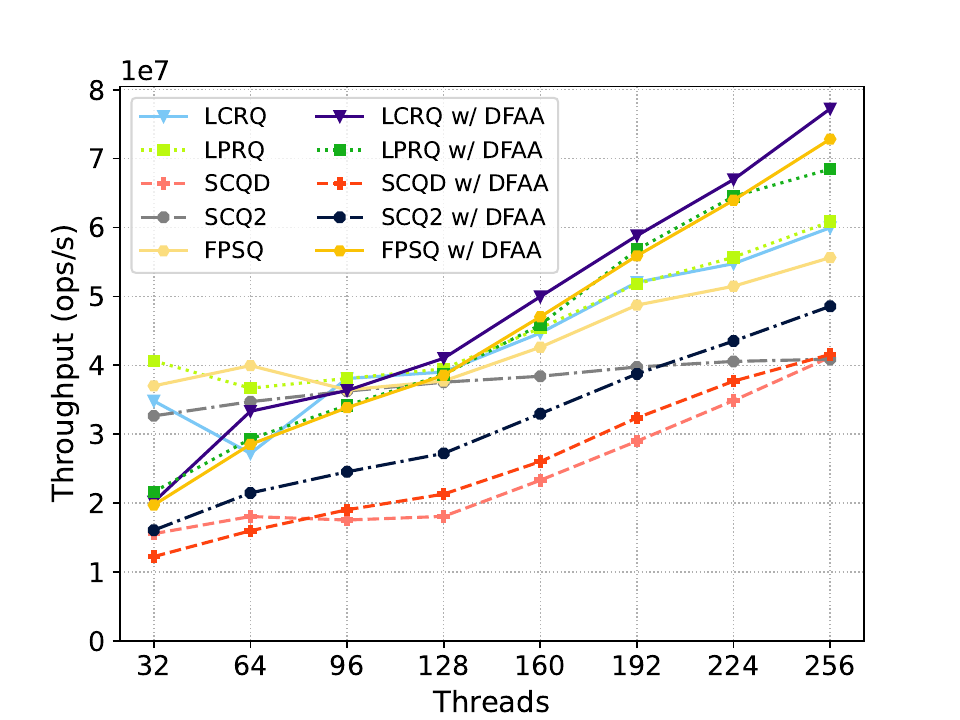}
    \caption{Enqueue - dequeue with DFAA}
    \label{fig:dfaa_pairwise}
\end{subfigure}
\hfill
\begin{subfigure}{0.48\textwidth}
    \centering
    \includegraphics[width=\linewidth]{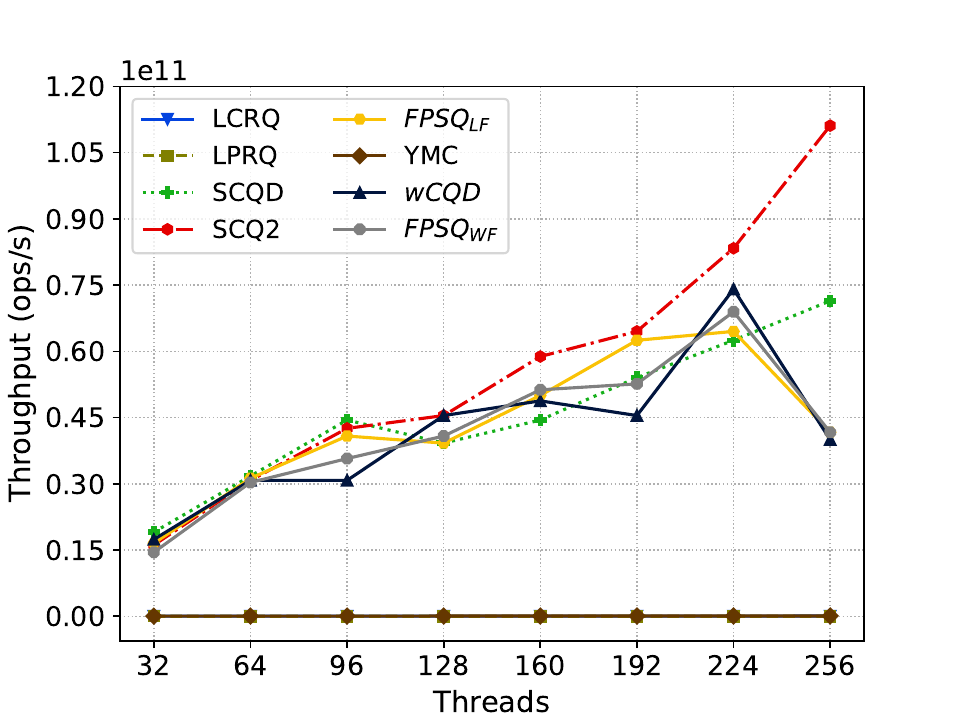}
    \caption{Empty dequeue}
    \label{fig:empty}
\end{subfigure}

\caption{Throughput for various queues and scenarios. \emph{Higher is better}. Subfigures \textbf{(a)}-\textbf{(d)} compare LCRQ, LPRQ, SCQD, wCQD, SCQ2, and YMC with lock-free $FPSQ_{LF}$ and wait-free $FPSQ_{WF}$. Subfigures \textbf{(e)} compare LCRQ, LPRQ, SCQD, SCQ2, and $FPSQ_{LF}$ with their DFAA-integrated variants. Subfigure \textbf{(f)} shows the result of empty dequeue benchmark. \emph{(Higher is better.)}}
\label{fig:benchmark}

\end{figure*}

\begin{figure*}[ht]
\centering

\begin{subfigure}{0.48\textwidth}
    \centering
    \includegraphics[width=\linewidth]{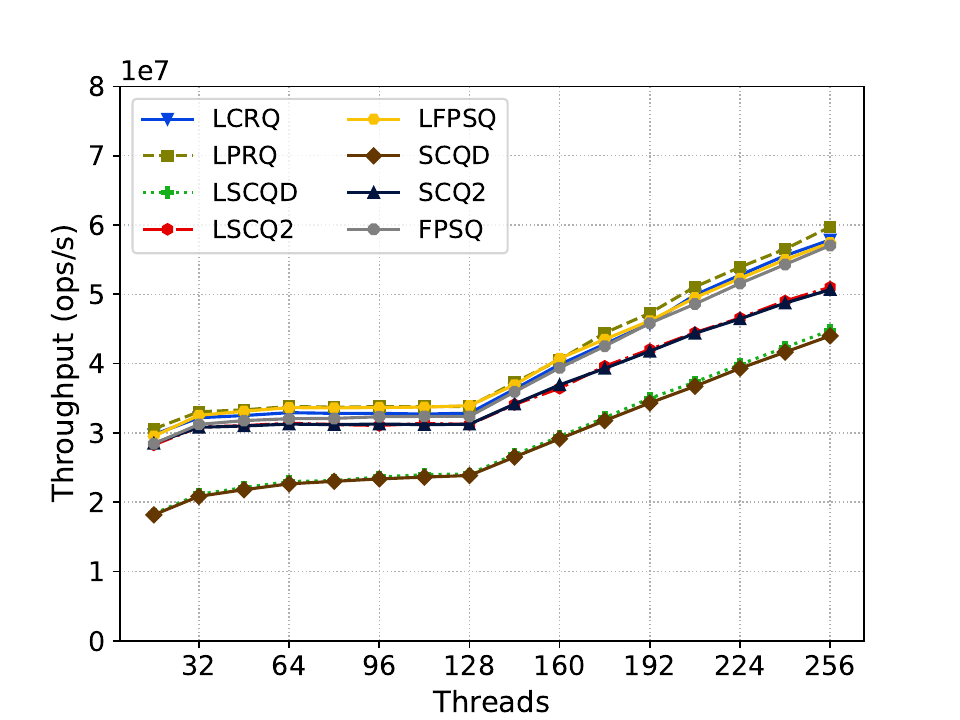}
    \caption{Enqueue 50\% - dequeue 50\% (halfhalf)}
    \label{fig:unbounded_halfhalf}
\end{subfigure}
\begin{subfigure}{0.48\textwidth}
    \centering
    \includegraphics[width=\linewidth]{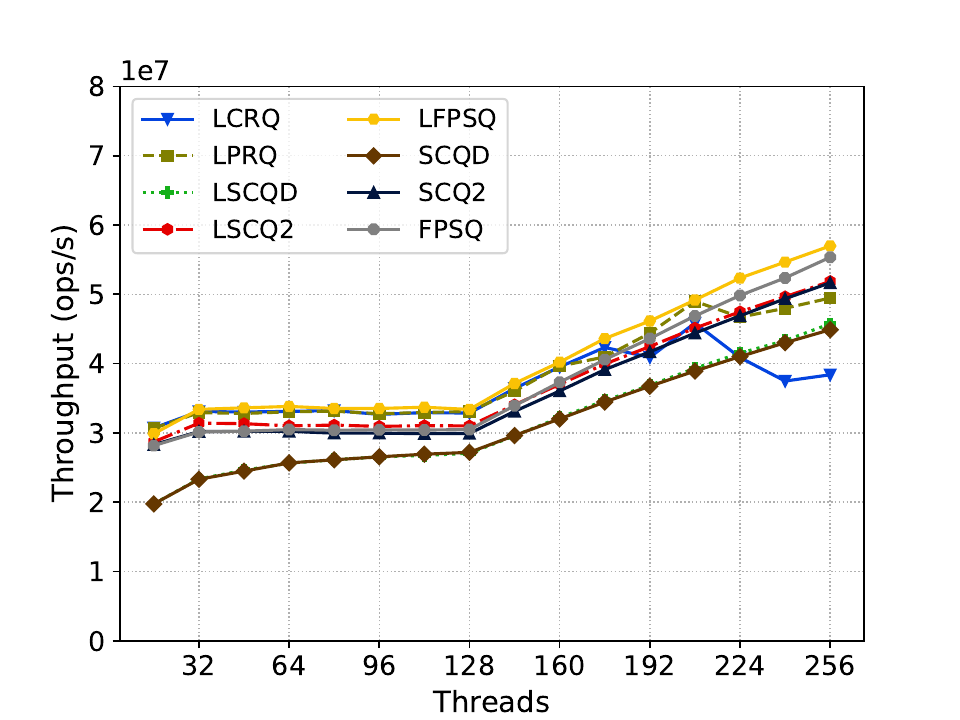}
    \caption{2 enqueues 50\% - 2 dequeues 50\%}
    \label{fig:unbounded_halfhalf2}
\end{subfigure}
\hfill

\begin{subfigure}{0.48\textwidth}
    \centering
    \includegraphics[width=\linewidth]{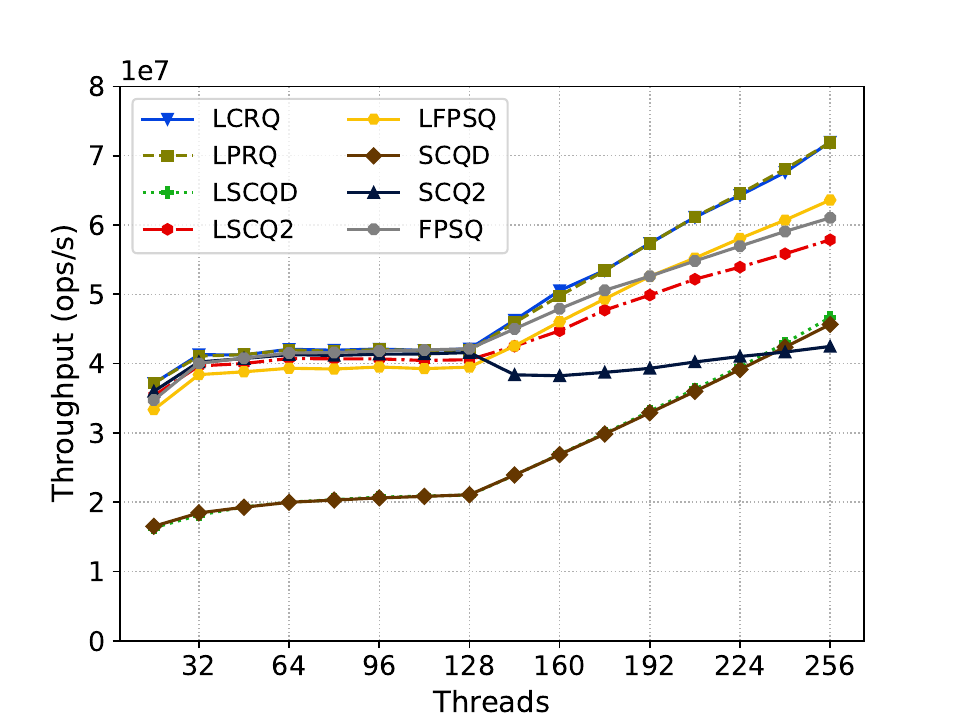}
    \caption{Enqueue - dequeue}
    \label{fig:unbounded_pairwise}
\end{subfigure}
\begin{subfigure}{0.48\textwidth}
    \centering
    \includegraphics[width=\linewidth]{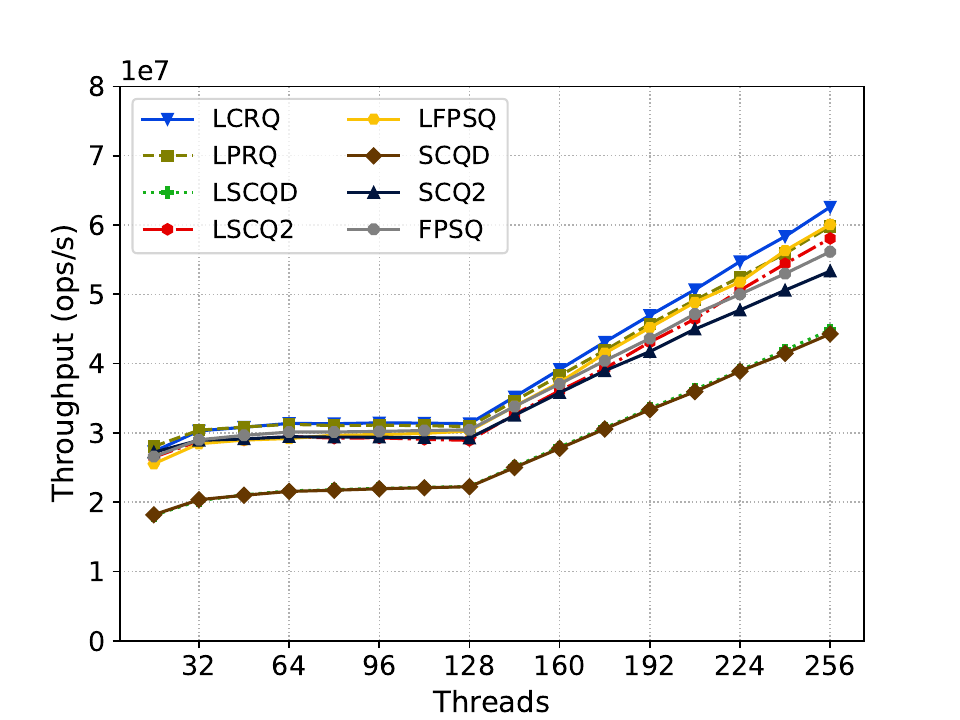}
    \caption{2 enqueues - 2 dequeues}
    \label{fig:unbounded_pairwise2}
\end{subfigure}

\caption{The throughput of unbounded queues: LCRQ, LPRQ, LFPSQ, LSCQD and LSCQ2 and their bounded variants on the benchmarks. The FPSQ variant we use for this benchmark is the lock-free $FPSQ_{LF}$. \emph{(Higher is better.)}}
\label{fig:ubounded_benchmark}

\end{figure*}

\begin{figure}[h]
\begin{subfigure}{0.48\textwidth}
    \centering
    \includegraphics[width=\linewidth]{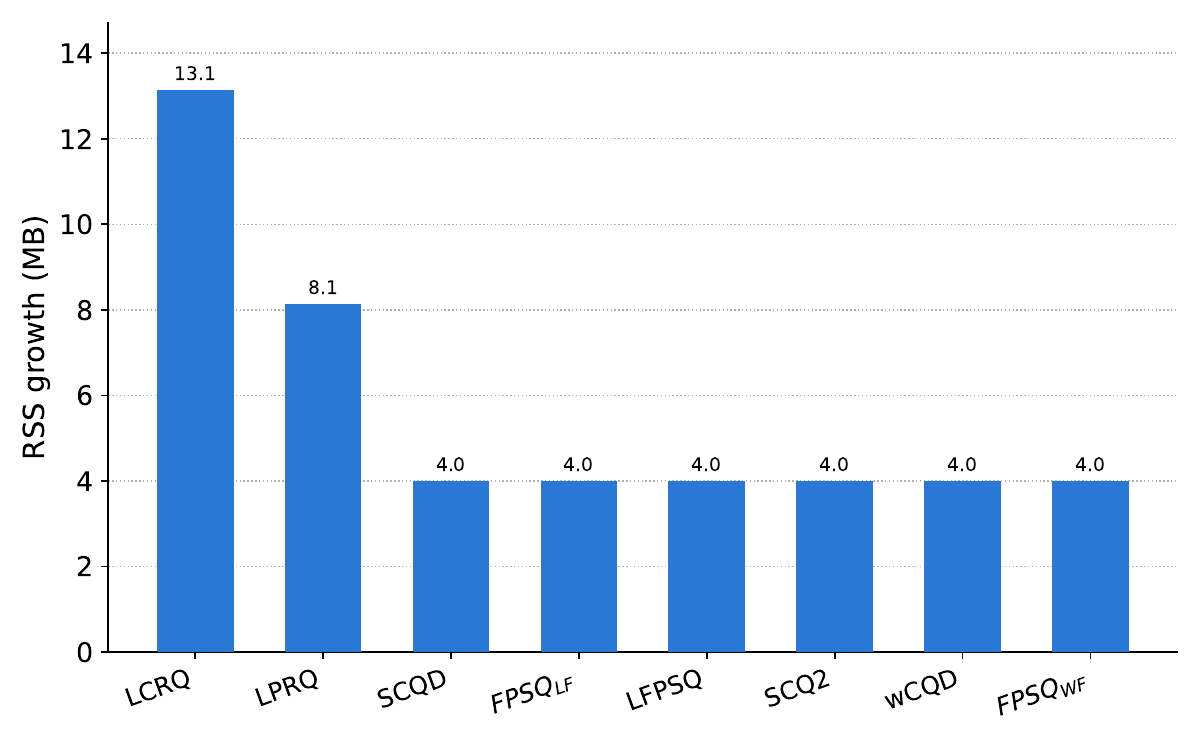}
    \caption{Normal scenario RSS (MB), \emph{lower is better}}
    \label{fig:rss_normal}
\end{subfigure}
\begin{subfigure}{0.48\textwidth}
    \centering
    \includegraphics[width=\linewidth]{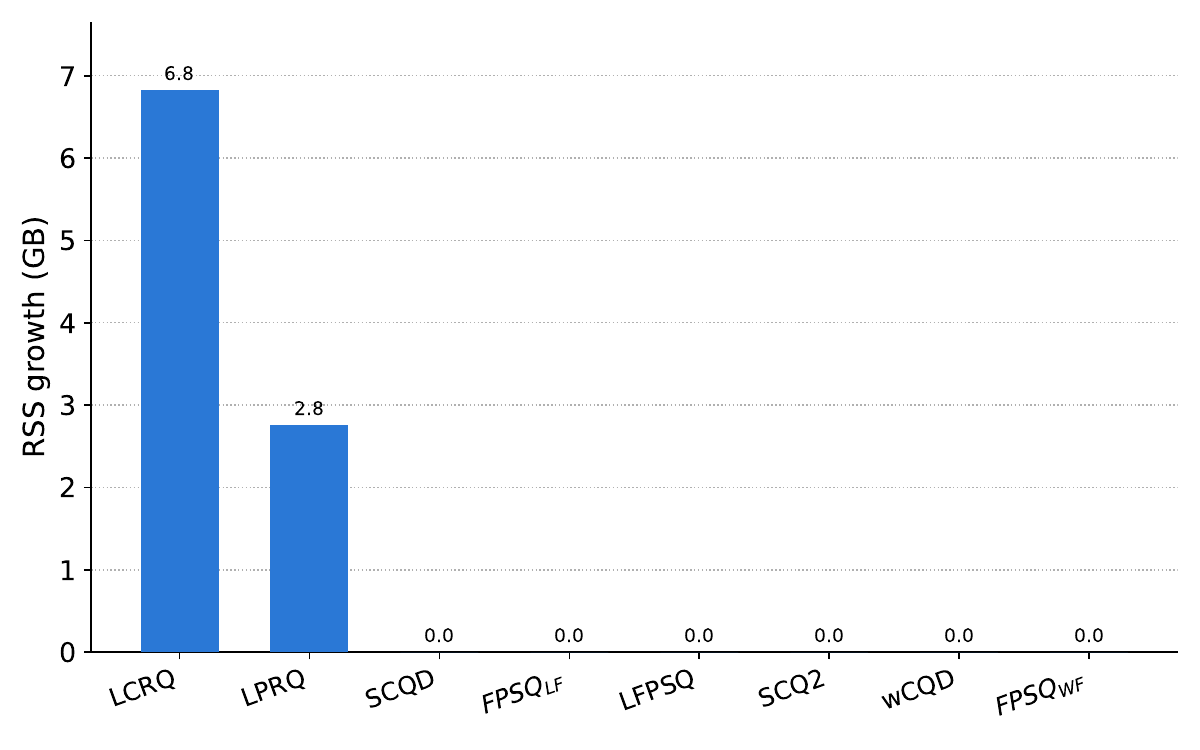}
    \caption{Complex scenario RSS (GB), \emph{lower is better}}
    \label{fig:rss_extreme}
\end{subfigure}
  \caption{The Resident Set Size (RSS) growth of LCRQ, LPRQ, LFPSQ, FPSQ, SCQD and SCQ2 on the (a) \emph{normal} workload and (b) \emph{complex} workload with 256 threads.}
  \label{fig:rss}
\end{figure}

\FloatBarrier

Figure \ref{fig:benchmark_pairwise}, \ref{fig:benchmark_pairwise2}, \ref{fig:benchmark_halfhalf}, and \ref{fig:benchmark_halfhalf2} show that $FPSQ_{LF}$, LCRQ, and LPRQ achieve the same level of throughput. $FPSQ_{LF}$ outperforms SCQD by up to 2.1 $\times$, SCQ2 by up to 1.3 $\times$, and the YMC queue by up to 1.2 $\times$ individually. $FPSQ_{WF}$ yields comparable performance with the YMC queue in terms of the wait-free queue comparison.

\subsubsection*{DFAA Benchmarks}
To explore the compatibility of FPSQ with the latest highly scalable atomic primitives, we integrate DFAA~\cite{DFAA} into LCRQ, LPRQ, SCQD, SCQ2, and $FPSQ_{LF}$ ($FPSQ_{WF}$ exhibits similar performance.) We use the same setup from the \emph{enqueue - dequeue} benchmark to test the performance of DFAA-integ\-rated variants.

Integrated with DFAA, LCRQ and FPSQ remain in the lead in Figure~\ref{fig:dfaa_pairwise}. We can observe that FPSQ benefits more than the other queues from DFAA. As can be seen, SCQD and SCQ2 benefit from DFAA to a limited extent. For SCQD and SCQ2, we believe that other atomic operations, such as Load, block DFAA. By splitting \emph{fq}, we greatly reduced the probability of Load and DFAA conflicting on the same variable; thus, FPSQ significantly benefits from DFAA.

\subsubsection*{Empty Dequeue Benchmark} As in Figure ~\ref{fig:empty}, we run a benchmark to perform dequeue on an empty queue. In this benchmark, all threads only dequeue for all iterations. LCRQ, LPRQ and YMC queue perform poorly on this benchmark, while other queues show varying performance across different thread counts, with SCQ2 performing the best.

\subsubsection*{Unbounded Queues Benchmark}
We also evaluated performance of LFPSQ and compared it against plain SCQ and FPSQ ring buffers as well as against LCRQ and LPRQ.
Figure~\ref{fig:ubounded_benchmark} shows the throughput of unbounded lock-free queues. In the \emph{halfhalf} benchmark, the throughput differences between LFPSQ, LCRQ, and LPRQ are very small, falling within the noise range. However, in the \emph{2 enqueues 50\% - 2 dequeues 50\%} benchmark, LFPSQ wins with a high thread count, while LCRQ and LPRQ both experience varying degrees of performance degradation. In both benchmarks, LSCQ2 performs similarly to LCRQ, LPRQ, and LFPSQ, while LSCQD shows a performance gap compared to these queues.

In the \emph{pairwise} benchmark, LCRQ and LPRQ outperform LFPSQ, LSCQD, and LSCQ2. In the \emph{2 enqueues - 2 dequeues} benchmark, LCRQ wins by a small margin, LFPSQ and LPRQ are almost identical, and LSCQ2 is also close to the three leaders. We would like to reiterate our statement that while LFPSQ is not the absolute winner in terms of performance, its portability and ability to support data of arbitrary length are features that LCRQ lacks.

\subsubsection*{Memory Consumption Benchmark}
We measure queue memory growth under two benchmarks: a \emph{normal} workload, consisting of 50\% enqueues and 50\% dequeues, and an \emph{complex} workload, consisting of several consecutive enqueues followed by several consecutive dequeues. As Figure~\ref{fig:rss} shows, all queues exhibit relatively low memory growth under the normal workload, although LPRQ and LCRQ consume more memory than the other queues. Under the second workload, however, LCRQ and LPRQ experience a dramatic increase in memory usage, particularly at high thread counts (the experiment uses 256 threads). This result is consistent with previously reported SCQ results~\cite{nikolaev:LIPIcs:2019:11335} and has two main causes: premature queue closure and delayed memory reclamation.

\section{Related Work}

The Michael-Scott queue~\cite{Michael:1998:NAP:292022.292026} is one of the most well-known lock-free queue algorithms. It represents the queue as a linked list, coordinating concurrent access through CAS (compare-and-swap) operations on the head and tail pointers. Since nodes are allocated dynamically and later retired, the queue's memory usage is unbounded, making a safe memory reclamation (SMR) mechanism necessary to reclaim retired nodes. Several works~\cite{baskets, kpWFQUEUE, Moir:2005:UEI:1073970.1074013, ostrovsky} reduce Head/Tail pointer contention by retrying synchronization at an alternate queue position on CAS failure.

To improve scalability, several queue designs replace CAS-based updates with FAA (fetch-and-add) operations. The \emph{infinite array queue}~\cite{Morrison:2013:FCQ:2442516.2442527} is a canonical example: enqueue and dequeue operations use FAA to advance the tail and head positions, respectively, while CAS is reserved for accessing individual cells. By reducing contention on shared indices, FAA-based designs typically achieve better scalability than purely CAS-based approaches.

LCRQ~\cite{Morrison:2013:FCQ:2442516.2442527} is a highly scalable lock-free MPMC queue built as a linked list of Concurrent Ring Queues (CRQs). Linking multiple CRQs together allows LCRQ to avoid livelock while sustaining excellent throughput under contention. However, LCRQ suffers from two notable limitations. First, its reliance on CAS2 operations limits portability to architectures that lack such primitives or implement them inefficiently. Second, since CRQs are dynamically allocated and linked, LCRQ requires SMR to safely reclaim them.

LPRQ~\cite{LPRQ} eliminates the dependency on CAS2 while retaining the general linked-ring structure of LCRQ. It still requires SMR, however, and reserves queue cells using thread identifiers. As a result, users must take care that these reserved identifiers do not conflict with application data stored in the queue.

SCQD~\cite{nikolaev:LIPIcs:2019:11335} is a bounded lock-free MPMC queue designed to deliver high scalability while remaining memory efficient and portable. Unlike linked-list-based queues such as LCRQ~\cite{Morrison:2013:FCQ:2442516.2442527}, SCQD avoids CAS2, dynamic memory allocation, and external SMR schemes entirely. These properties make it well suited to environments such as kernels, embedded systems, and memory pools, where blocking operations and external dependencies are undesirable. SCQ2~\cite{nikolaev:LIPIcs:2019:11335} extends SCQD by reintroducing CAS2. This design improves memory efficiency and exposes a fully lock-free ring buffer while still avoiding the need for SMR. However, its portability is similarly limited by the requirement for CAS2 support. Moreover, we find that SCQ2's performance is constrained by additional LOAD operations needed to detect "full" queues.

YMC queue~\cite{Yang:2016:WQF:2851141.2851168} is a wait-free MPMC queue that matches the throughput of FAA-based lock-free designs while offering a better progress guaranty. The queue is organized as a linked list of fixed-size segments, and enqueue and dequeue operations use FAA to claim slots within a segment, falling back to CAS only when a segment is exhausted and a new one must be linked in. To ensure wait-freedom, the YMC queue employs a helping mechanism that allows lagging threads to have their operations completed by others, preventing unbounded delay under contention. This combination of FAA-based fast paths and cooperative helping allows the YMC queue to achieve performance comparable to purely lock-free FAA-based queues. Unfortunately, YMC's memory reclamation technique is not memory-bounded~\cite{YMCbug}, which some prior work considers a prerequisite for wait-freedom.

The LMAX Disruptor~\cite{thompson2011disruptor} coordinates producers and consumers over a pre-allocated ring buffer using atomic sequence counters instead of locks, avoiding contention, garb\-age-collection overhead, and false sharing. However, it is neither a strictly lock-free nor a wait-free queue, as its progress guarantees depend on the chosen waiting strategy. Accordingly, its authors describe it as merely \emph{lock-avoiding}.

Fatourou-Kallimanis's queue~\cite{Fatourou:2012:RCS:2145816.2145849} leverages flat combining to construct a concurrent queue, but it does not scale well on large multicore systems, as reported in \cite{Morrison:2013:FCQ:2442516.2442527, Yang:2016:WQF:2851141.2851168}.

For high performance atomic primitives, DFAA~\cite{DFAA} improves scalability by distributing FAA operations from a single variable to multiple aggregators. Although it yields good performance on high core counts, DFAA itself is not lock-free. Big Atomics~\cite{BigAtomics} implements LL/SC for larger data types with adjacent multiple words. It provides both lock-free and wait-free algorithms.

\section{Conclusions}

In this paper, we presented FPSQ, a flexible and performant multi-producer multi-consumer (MPMC) ring-buffer queue. FPSQ eliminates the performance bottleneck of the original design, the internal \emph{fq} component, by replacing it with a smaller SCQD ring buffer that transfers excess or deficit thread-local indices between threads in batches. Unlike \emph{fq}, which must be accessed on every queue operation, the internal SCQD buffer is accessed only occasionally, amortizing synchronization costs across multiple indices.

Our evaluation shows that FPSQ achieves performance comparable to LCRQ while outperforming previous SCQ variants, both with and without DFAA. Moreover, FPSQ supports entries of arbitrary size, facilitating its integration into existing concurrency libraries, runtime systems, and programming-language frameworks. By combining high performance with portability and strong progress guarantees, FPSQ provides a practical foundation for implementing concurrent communication abstractions in systems software and language runtimes.

To the best of our knowledge, FPSQ also achieves the highest performance among existing wait-free queues. In contrast to YMC, which does not provide the required memory-bounded behavior, and wCQ, which incurs additional costs by doubling the number of enqueue and dequeue operations, FPSQ combines wait-free progress with high performance and predictable memory consumption. These results demonstrate that careful queue design can bring strong progress guarantees closer to the performance of highly optimized lock-free alternatives, making them more practical for reusable concurrency abstractions in programming languages and runtime systems.

\section*{Availability}
FPSQ's code and benchmark are available at \url{https://github.com/rusnikola/lfqueue}

\FloatBarrier

\bibliography{lockfree}

\end{document}